\documentclass[%
 reprint,
superscriptaddress,
bibnotes,
amsmath,amssymb,
aps,
pra,
floatfix,
]{revtex4-2}

\usepackage{graphicx}
\usepackage{dcolumn}
\usepackage{bm}
\usepackage{hyperref}
\usepackage{chemformula} 
\usepackage{physics}
\usepackage{upgreek}
\usepackage{cleveref}

\graphicspath{{./Figures/}}
\newcommand{\etal}{\textit{et al. }}
\newcommand{\tu}[1]{\textup{#1}}

\newcommand{\dvt}[1]{\frac{\mathrm{d} {#1}}{\mathrm{d} t}}

\newcommand{\RNum}[1]{\uppercase\expandafter{\romannumeral #1\relax}}
\newcommand{\SI}[1]{\textit{Supplementary section {#1}}}

\newcommand{\dvthat}[1]{\frac{\mathrm{d} {#1}}{\mathrm{d} \widehat{t}}}
\renewcommand{\vu}[1]{\widetilde{\mathbf{#1}}}
\newcommand{\SV}[1]{\textit{Supplementary video {#1}}}

\renewcommand{\figurename}{Fig.}
\makeatletter
\renewcommand*{\fnum@figure}{{\normalfont\bfseries \figurename~\thefigure}}
\makeatother
\renewcommand{\tablename}{Table.}
\makeatletter
\renewcommand*{\fnum@table}{{\normalfont\bfseries \tablename~\thetable}}
\makeatother

\Crefformat{equation}{Eq.~#2#1#3}
\Crefrangeformat{equation}{Eqs.~#3#1#4$-$~#5#2#6}
\Crefmultiformat{equation}{Eqs.~#2#1#3}{ and~#2#1#3}{, #2#1#3}{ and~#2#1#3}
\Crefformat{figure}{Fig.~#2#1#3}
\Crefrangeformat{figure}{Figs.~#3#1#4$-$~#5#2#6}
\Crefmultiformat{figure}{Figs.~#2#1#3}{ and~#2#1#3}{, #2#1#3}{ and~#2#1#3}
\Crefformat{table}{Table.~#2#1#3}
\Crefrangeformat{table}{Tables.~#3#1#4$-$~#5#2#6}
\Crefmultiformat{table}{Tables.~#2#1#3}{ and~#2#1#3}{, #2#1#3}{ and~#2#1#3}

\begin{document}


\title{Dynamic Mechanics of Single-Polymer Chains Under Forced Sinusoidal Oscillation}

\author{Nagaraj Nagalingam}
\affiliation{Department of Chemical and Biomolecular Engineering, National University of Singapore, Singapore 117585}
\author{Zi-En Ooi}
\affiliation{Home Team Science and Technology Agency (HTX), 1 Stars Avenue, Singapore 138507}
\author{Beatrice W. Soh}
\email{bwysoh@nus.edu.sg}
\affiliation{Department of Chemical and Biomolecular Engineering, National University of Singapore, Singapore 117585} 

\date{\today}

\begin{abstract}
Dynamic mechanical analysis, which measures how a material responds to oscillatory loading, is central to understanding how polymeric materials store and dissipate energy, yet the molecular origins of this response are inferred and not observed directly. In this work, we perform its single-molecule analog by driving pre-stretched DNA molecules in a planar elongational electrokinetic field with sinusoidal forcing at frequencies 0.05–8\,Hz. The quantitative agreement between experiments, a one-dimensional worm-like chain model and three-dimensional Brownian dynamics simulation validates the proposed model. Across contour lengths, persistence lengths and viscosities, the amplitudes of DNA extension collapse onto common frequency response curves, set by the tension-dependent stiffness of the chain at low frequency and by viscous drag at high frequency. In contrast, while the phase response is reproduced by Brownian dynamics simulations, the extension-only spring model exhibits reduced delays with a dependence on tension, consistent with the finite time for tension to propagate along the chain. Hence, amplitude and phase offer complementary probes of single-polymer mechanics, opening a route to dynamic mechanical spectroscopy of individual macromolecules.
\end{abstract}

\maketitle

\onecolumngrid 

\clearpage
\twocolumngrid

\clearpage \pagebreak
\noindent\textbf{\large Introduction}\\
\indent Understanding the non-equilibrium dynamics of individual polymer chains is fundamental to describing the behavior of polymeric materials under applied external forcing \cite{larson1999,10.1122/1.5013246}. The deformation of a polymer chain reflects a competition among applied forces, entropic elasticity, hydrodynamic drag and thermal fluctuations, giving rise to conformational dynamics that cannot be inferred from equilibrium properties alone. Single-molecule experiments using fluorescently labeled DNA as a model semiflexible polymer have provided direct access to these dynamics \cite{10.1002/recl.19490681203}. These observations showed that the response of a polymer depends not only on the applied forcing, but also on its initial conformation and deformation history \cite{10.1126/science.276.5321.2016,10.1126/science.1086070}, providing molecular-level insight into the nonequilibrium behavior of polymer solutions \cite{10.1016/j.jnnfm.2005.05.011, 10.1038/s41467-019-09627-7}. Much of this understanding, however, has been developed under steady or stepwise changes in the applied force \cite{10.1122/1.5013246}.

Time-dependent forcing is ubiquitous in the deformation and transport of soft materials, from flexible filaments in unsteady flows \cite{10.1017/jfm.2022.1040,10.1103/84g7-fmcv} to the dynamics of biological hair-like organelles \cite{10.1038/s42254-019-0129-0}. Such forcing introduces an external timescale that competes with the intrinsic relaxation dynamics of the polymer chain, such that the response depends on how rapidly the polymer can deform and relax relative to the imposed perturbation \cite{10.1038/s41467-022-32876-y}. Despite its prevalence, this regime has received comparatively little attention at the single-molecule level. Existing work has focused on large amplitude oscillatory elongational flows, where single-molecule experiments and Brownian dynamics simulations have revealed complex cycles of compression, reorientation and stretching, together with distinct dynamical regimes governed by forcing strength and frequency \cite{10.1021/acs.macromol.6b01606,10.1103/PhysRevFluids.1.053301}. In these studies, the alternating elongational and compressional axes drive repeated changes in polymer orientation and conformation. By contrast, the dynamic response of individual polymer chains to periodic perturbations about a controlled, pre-stretched state remains largely unexplored. Unlike large amplitude oscillatory flows that drive repeated conformational changes, such measurements would enable the frequency-dependent response to be characterized at different mean extensions, providing direct access to how the dynamic behavior of a polymer evolves about its stretched state.

Polymers often operate under sustained tension, both in strong flows and in biological settings \cite{10.1063/1.4958719,10.1016/j.jnnfm.2005.05.011}, making the response of stretched chains to time-varying forces broadly relevant. Applying periodic perturbations about a pre-stretched state is conceptually analogous to dynamic mechanical analysis of bulk materials \cite{menard2020dynamic}, in which oscillatory loading probes the frequency-dependent mechanical response about a prescribed deformation state. At the single-polymer level, the amplitude and phase of the extension response provide complementary measures of how a chain responds to periodic forcing. Near full extension, the nonlinear force–extension relation causes the chain to stiffen sharply \cite{10.1038/ncomms15478}, while internal conformational relaxation and tension redistribution may introduce additional timescales under rapid forcing \cite{10.1209/epl/i1999-00368-1}. These considerations raise the question of whether the frequency-dependent response can be described solely by nonlinear elasticity and viscous drag, or whether additional internal polymer dynamics become important. Addressing this question could extend the concept of dynamic mechanical spectroscopy to individual polymer chains, providing a means to probe their mechanical response under controlled pre-stretch conditions.

In this work, we probe the frequency-dependent dynamics of individual DNA molecules about controlled pre-stretched states by superimposing sinusoidal electrophoretic forcing on a nonzero mean field. We systematically characterize the frequency-dependent amplitude and phase of the molecular extension across a range of mean stretching strengths and forcing amplitudes. We perform experiments with T4 and $\lambda$ phage DNA to vary the contour length, while changes in ionic strength and solvent viscosity allow us to tune the persistence length and hydrodynamic drag respectively. We interpret these measurements using a reduced one-dimensional nonlinear spring oscillator model incorporating worm-like chain elasticity and viscous drag, complemented by three-dimensional Brownian dynamics simulations employing a bead-rod chain. Together, these results establish oscillatory forcing as an approach to probe the dynamic mechanical response of individual polymer chains, and reveal how nonlinear elasticity, viscous drag and internal relaxation shape their response.\\

\begin{figure*}[t]
    \centering
    \includegraphics[width=\linewidth]{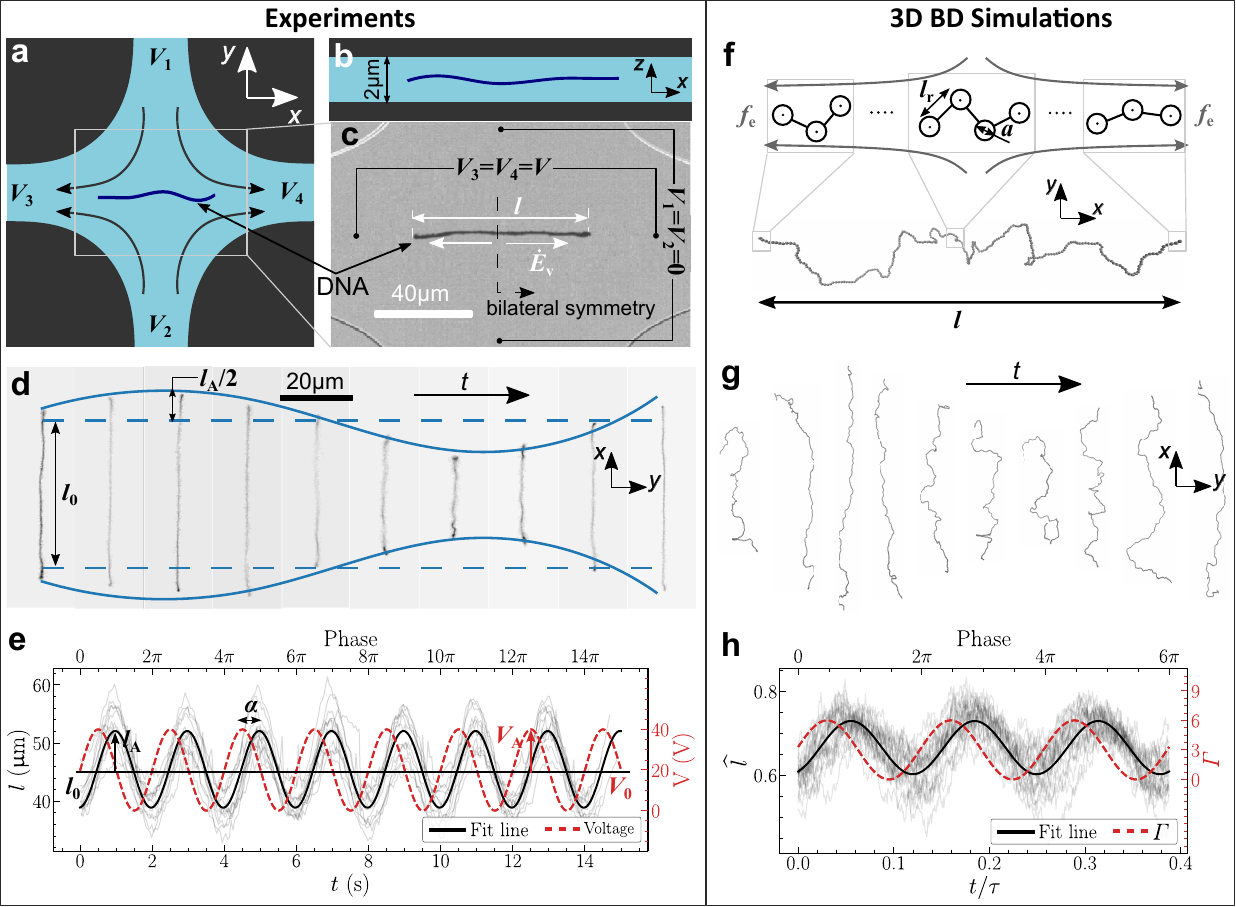}
    \caption{\textbf{Experimental and simulation setup for oscillatory stretching of DNA molecules.} \textbf{a,b.} Schematics of the cross-slot microfluidic device in two views: bottom (\textbf{a}) and side (\textbf{b}). \textbf{c.} Representative image of a stretched DNA molecule in a planar elongational field established with $V_1=V_2=0$ and $V_3=V_4=V$, showing its extension $l$ projected along the elongational $x$-axis. \textbf{d,e.} Representative images and the corresponding extension trace over time $t$ of a T4 DNA molecule driven by an oscillating planar elongational field, $V=V_0+V_\tu{A}\sin(\omega t)$, with $V_0=V_\tu{A}=20$\,V and a frequency of 0.5\,Hz. The blue lines are guides to the eye, with the dashed and solid lines representing the mean and instantaneous position of the DNA chain ends respectively. The dashed red line shows the applied voltage and the solid black line is a sinusoidal fit to the extension $l$ of 15 individual trajectories. The mean extension $l_0$ and oscillation amplitude $l_\tu{A}$ are as annotated, and $\alpha$ is the phase difference between the applied voltage and the extension. A representative video is made available in \SV{1}. \textbf{f.} Schematic of the three-dimensional (3D) Brownian dynamics (BD) model, a bead--rod chain of $N=300$ beads with rod length $l_\tu{r}$ and bead diameter $a$, subjected to a net external force $f_\tu{e}$ along the $x$-direction. \textbf{g,h.} Representative BD simulation snapshots and the corresponding extension trace under oscillatory forcing. The dashed red line shows the applied dimensionless oscillatory force, $\varGamma = \varGamma_0 + \varGamma_\tu{A}$ (see \Cref{eq:dimlessgove2}), and the solid black line is a sinusoidal fit to the average dimensionless extension $\widehat{l}$ of 20 individual trajectories, with $\tau$ being the characteristic time.}
    \label{Figure_1}
\end{figure*}

\noindent\textbf{\large Results}\\
\noindent\textbf{Oscillatory stretching experiments on single DNA molecules}\\
\indent We performed oscillatory planar elongational electrokinetic experiments on single DNA molecules in a cross-slot microfluidic device. The polydimethylsiloxane (PDMS) channel was 2\,$\upmu$m deep and sealed against a glass slide (\Cref{Figure_1}a-c). The voltages applied along the $y$-direction were held at zero ($V_1=V_2=0$), while an oscillatory field was applied along the $x$-direction with $V_3=V_4=V$, where $V=V_0+V_\tu{A}\sin(\omega t)$, $V_0$ is the mean voltage, $V_\tu{A}$ is the amplitude of alternating voltage and $\omega$ is the angular frequency of oscillation. This process is the single-molecule counterpart of a dynamic mechanical analysis frequency sweep under a static preload, where $V_0$ sets the mean stretch of the molecule, $V_\tu{A}$ sets the oscillatory load and $\omega$ is varied. Experiments were carried out with T4 and $\lambda$ (dimer) DNA molecules, which differ in contour length. For T4 DNA, we varied ionic strength using 0.5x Tris-borate-EDTA buffer (TBE; 32.3\,mM) and 0.05x TBE (3.8\,mM), thereby changing its persistence length \cite{10.1021/acs.macromol.0c01706}. We also varied solution viscosity by adding 18\,wt\% sucrose. YOYO-1 stained DNA molecules were imaged using fluorescence microscopy at 20 frames per second.

We define the instantaneous extension of the molecule, $l$, as the chain length projected onto the elongational $x$-axis. \Cref{Figure_1}d,e illustrates a representative observed response for a T4 DNA molecule subjected to a sinusoidal voltage $V_0=20\,\tu{V}$ and $V_\tu{A}=20\,\tu{V}$ at 0.5\,Hz. We fitted the extension from 15 trajectories to $l(t)=l_0+l_\tu{A}\sin(\omega t-\alpha)$, where $l_0$ and $l_\tu{A}$ are the mean extension and amplitude of oscillation respectively, and $\alpha$ is the phase lag relative to the oscillatory component of the applied voltage. More details on the experimental setup are reported in the Methods section.\\

\noindent\textbf{Brownian dynamics simulations of an oscillating DNA molecule}\\
\indent To interpret the experiments, we used two models at different levels of description. The first is a three-dimensional (3D) Brownian dynamics (BD) model that fully resolves the chain conformation, in which DNA is represented as a linear bead--rod chain of $N$ beads connected by $N-1$ rigid rods of equal length $l_\tu{r}=10$\,nm (see \Cref{Figure_1}f) \cite{10.1021/acs.macromol.0c01322,10.1021/acs.macromol.8b01879}. The drag force on each bead is given by Stoke's law as \cite{stokeslaw}
\begin{equation}
    \va{F}_i^\tu{d} = \gamma_\tu{b} k_\tu{B} T \left(\va{u}_i - \frac{\tu{d}\va{r}_i}{\tu{d}t}\right),
\end{equation}
where $\gamma_\tu{b}$ is the inverse of the diffusion coefficient and $\va{u}_i$ is the fluid velocity in the absence of DNA, which equals zero in this work. We neglect inertia since the mass of a bead (chain) is very small, so the forces on each bead sum to zero as $\va{F}^\tu{d}_i + \va{F}^\tu{e}_i + \va{F}^\tu{asstd}_i = 0$, where $\va{F}^\tu{e}_i$ is the applied external force representing the electrophoretic force in the experiments and $\va{F}^\tu{asstd}_i$ represents the assortment of remaining forces, which include electrostatic (intramolecular), bending, excluded volume, constraint and Brownian forces (see Methods section). The model is free-draining, so hydrodynamic interactions between beads are neglected. Rearranging the force balance, we arrive at a Langevin equation that describes the motion of each bead as
\begin{equation}
    \frac{\tu{d}\va{r}_i}{\tu{d}t} = \frac{1}{\gamma_\tu{b} k_\tu{B} T}(\va{F}^\tu{e}_i + \va{F}^\tu{asstd}_i).
\end{equation}
This Langevin equation is solved using the predictor–corrector algorithm suggested by Liu \cite{10.1063/1.456389}. Details of the solution procedure are discussed in \SI{1}. \Cref{Figure_1}g,h illustrates a representative response of the BD model subjected to a sinusoidal external force. The dimensionless extension ($\widehat{l}$), characteristic time ($\tau$) and applied dimensionless oscillatory force ($\varGamma = \varGamma_0 + \varGamma_\tu{A}$) are defined below.\\

\noindent\textbf{Damped nonlinear spring model of a stretched DNA molecule}\\
\indent Although the BD model captures the full chain conformation and its thermal fluctuations, it is computationally expensive and does not by itself identify which physical ingredients significantly govern the response. Therefore, we also developed a reduced one-dimensional (1D) model for the molecular extension, retaining worm-like chain elasticity and an effective viscous drag. Unlike the BD model, it does not resolve thermal fluctuations explicitly. However, the thermal effect is accounted for by the entropic elasticity of the worm-like chain.

The elasticity of stretched DNA is well described by the worm-like chain model \cite{10.1021/ma00130a008}, for which the tension is approximated by
\begin{equation}
    f_\tu{wlc} = \frac{k_\tu{B} T}{l_\tu{p}} \left[ \frac{1}{4(1-l/l_\tu{c})^2} - \frac{1}{4} + \frac{l}{l_\tu{c}} \right],
    \label{eq:fwlc}
\end{equation}
where $k_\tu{B}$ is the Boltzmann constant, $T$ is the absolute temperature, $l_\tu{p}$ is the persistence length and $l_\tu{c}$ is the contour length. At steady-state, this tension balances the net electrophoretic force $f_\tu{e}$ applied over the molecule (see Methods section for model calibration and details). 

To describe time-dependent stretching, we treat the molecule as a slender cylinder such that the overall drag coefficient over half the molecule is calculated as $\gamma = \pi\eta l / \ln{(l/2d)}$ \cite{10.1017/S002211207000215X}, where $\eta$ is the solution viscosity and $d$ is the cylinder diameter. Due to bilateral symmetry, each chain end moves with the velocity $\tu{d}l/2\tu{d}t$. Therefore, for uniform stretching or relaxation, the mean velocity along the half-chain is $\tu{d}l/4\tu{d}t$, giving a total drag of $\gamma\tu{d}l/4\tu{d}t$. Since inertia is negligible, the electrophoretic force on the half-chain balances the drag force and tension. With this condition, we arrive at the general governing equation for motion as
\begin{equation}
    \frac{\pi \eta l}{4\ln{(l/2d)}}  \dvt{l} + \frac{k_\tu{B} T}{l_\tu{p}}\left[ \frac{1}{4(1-l/l_\tu{c})^2} - \frac{1}{4} + \frac{l}{l_\tu{c}} \right] = f_\tu{e}.
\end{equation}
Upon non-dimensionalizing the length as $\widehat{l}=l/l_\tu{c}$, forces as $\widehat{f} = f l_\tu{p}/k_\tu{B}T$ and time as $\widehat{t}=t/\tau$, the above equation is represented in dimensionless form as
\begin{equation}
    \frac{\widehat{l}}{\ln{(\widehat{l}/2\widehat{d})}}  \dvthat{\widehat{l}} + \widehat{f}_\tu{wlc} = \widehat{f}_\tu{e},
    \label{eq:dimlessgove1}
\end{equation}
where $\tau=\pi\eta l_\tu{p}l_\tu{c}^2/4k_\tu{B}T$ and $\widehat{d}=d/l_\tu{c}$. Thus, $\tau$ and $l_\tu{c}$ are the characteristic time and length scales respectively.\\

\noindent\textbf{Force-free DNA relaxation validates both models}\\
\indent The most direct test of both models is the relaxation of a strongly stretched molecule after the field is switched off ($\widehat{f}_\tu{e}=0$). Under this condition, the entropic tension is balanced by viscous drag alone, thus isolating the drag term in \Cref{eq:dimlessgove1}. During relaxation, the molecule goes from a strongly stretched to weakly stretched state, and its effective hydrodynamic diameter changes accordingly. For a strongly stretched molecule, we take $d=2\,\tu{nm}$, the diameter of double-stranded DNA; for a weakly stretched molecule, transverse fluctuations along the $y$-direction can no longer be neglected, and we approximate $d\approx\sqrt{0.25\, l_\tu{c} l_\tu{p}/(1.5+\widehat{f}_\tu{wlc})}$ \cite{10.1021/ma300019a}. With these diameters, a power law fit to the drag term $\widehat{l}\tu{d}\widehat{l}/\ln{(\widehat{l}/2\widehat{d})}\tu{d}\widehat{t}$ (see \Cref{eq:dimlessgove1}) suggests an index of $l_\tu{c}^{1.55}$ and $l_\tu{p}^{1.2}$ for weakly stretched ($\widehat{l}\approx0.1-0.6$) and $l_\tu{c}^{1.9}$ and $l_\tu{p}^{1}$ for strongly stretched ($0.6\lessapprox\widehat{l}$) conditions respectively, see \SI{2}. This derived scaling for weakly stretched state agrees closely with previous measurements from literature, where correspondingly the longest relaxation times are discussed \cite{10.1126/science.8171336}. 

\begin{figure}[!t]
    \centering
    \includegraphics[width=\linewidth]{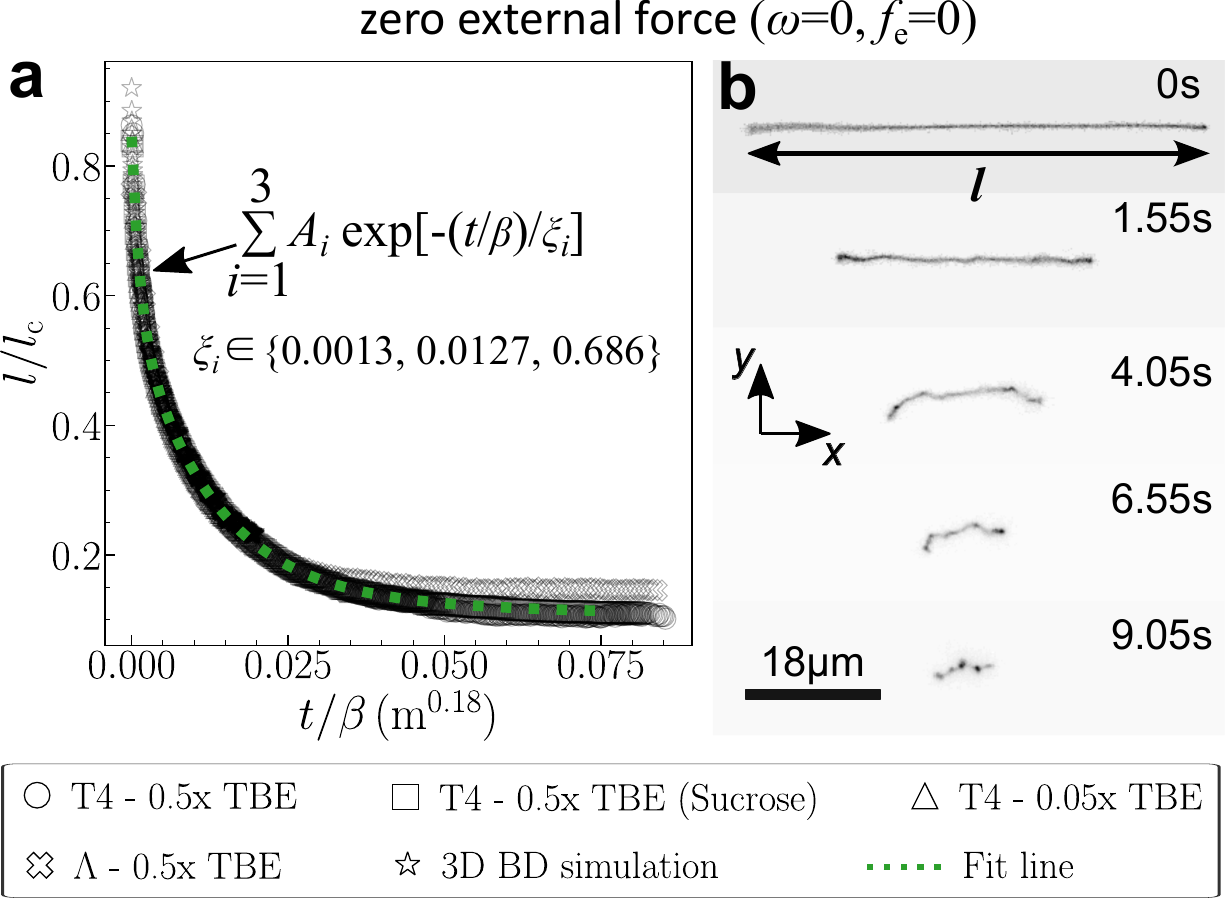}
    \caption{\textbf{Relaxation of stretched DNA in the absence of forcing.} \textbf{a.} Normalized extension $l/l_\tu{c}$ versus time scaled by $\beta$ (\Cref{eq:tau_col}), where $l_\tu{c}$ is the contour length. Markers show experiments in different solutions and the Brownian dynamics model, with simulation time calibrated as described in the text. The dotted green line is a sum of three-exponential fit to the experimental data, with $\beta \xi_i$ as the relaxation timescales. \textbf{b.} Representative images of a T4 DNA molecule from experiment. A representative video is made available in \SV{2}.}
    \label{Figure_2}
\end{figure}

Since chain relaxation spans both regimes, we scale using the average exponents with 
\begin{equation}
    \beta=\eta l_\tu{p}^{1.1}l_\tu{c}^{1.72}/k_\tu{B}T.  
    \label{eq:tau_col}
\end{equation}
As seen from \Cref{Figure_2}a, with this scaling obtained from the 1D model, the relaxation curves for all experimental conditions collapse onto a single master curve. This figure also shows the relaxation predicted by the Brownian dynamics model for a chain with $N=300$ and $l_\tu{p} = 50\,\tu{nm}$, corresponding to a DNA molecule with a contour length $l_\tu{c} = 3\,\upmu$m. To map simulation time onto physical time, we introduce a single calibration factor, determined by matching the simulated relaxation to the experimental data. By dividing the simulated time with a factor of four, the simulations fall on the same master curve. This calibration is consistent with the expected overestimate of friction in a free-draining model. In experiments, although the shallow channel screens hydrodynamic interactions beyond distances comparable to its depth, interactions between segments closer than this distance remain. Therefore, neglecting them leads the model to overestimate the viscous drag on the chain. The same factor is used for all subsequent BD simulations. 

As expected for an overdamped system, the master relaxation curve decays without oscillation (see \Cref{Figure_2}a,b), and is described by a complementary exponential decay function. This function is described by a sum of three exponentials, $\sum_{i=1}^{3} A_i \exp[-(t/\beta)/\xi_i]$, where $A_i$ are constant coefficients and $\xi_i$ are the corresponding scaling values. The Laplace transform of this function has poles at $s=-1/(\beta\xi_i)$, identifying $\beta \xi_i$ as the natural timescales of collapse. Upon fitting the complementary decay function to the relaxation curves in \Cref{Figure_2}a, we obtain $\xi_i \in \{0.0013,0.0127,0.686\}$ for $i\in\{1,2,3\}$ respectively. The shortest timescale of these, $\beta \xi_1$, governs the initial relaxation about the strongly stretched state and will be used in the analysis of the phase response subsequently. Having validated the treatment of elasticity and drag in both models, we now turn to molecules driven by a sinusoidal field.\\

\noindent\textbf{Stretched DNA under sinusoidal forcing}\\
\indent We consider molecules driven by the sinusoidal voltage $V=V_0+V_\tu{A}\sin{(\omega t)}$. Since the stiffness of the chain depends on its extension and the electrophoretic force produced by a given voltage differs between molecules and solutions, comparing responses across conditions requires expressing the forcing relative to the chain's own characteristic force and length scales. Using the electrophoretic force $f_\tu{e} = V\dot{E}_\tu{v}\, q\, l\, l_\tu{c}/8$ (see Methods section) and dividing \Cref{eq:dimlessgove1} by $\widehat{l}$, we obtain
\begin{gather}
    \frac{\widehat{f}_\tu{e}}{\widehat{l}} = \varGamma_0 + \varGamma_\tu{A}\sin{(\widehat{\omega}\widehat{t})},\hspace{0.5em} \tu{in which}
    \label{eq:Gamma} \\
    \varGamma_0 = \frac{V_0\,\dot{E}_\tu{v}\, q\, l_\tu{p} l_\tu{c}^2}{8k_\tu{B}T} \hspace{1em} \tu{and} \hspace{1em}
    \varGamma_\tu{A} = \frac{V_\tu{A}\,\dot{E}_\tu{v}\, q\, l_\tu{p} l_\tu{c}^2}{8k_\tu{B}T}, \nonumber
\end{gather}
where $\widehat{\omega}=\omega\tau$. The parameters $\varGamma_0$ and $\varGamma_\tu{A}$ compare the mean and oscillatory electrophoretic forcing with $k_\tu{B}T/l_\tu{p}$ as the entropic force scale. The equation of motion then becomes
\begin{gather}
        \frac{1}{\ln{(\widehat{l}/2\widehat{d})}}  \dvthat{\widehat{l}} + \frac{\widehat{f}_\tu{wlc}}{\widehat{l}} = \varGamma_0 + \varGamma_\tu{A} \sin{(\widehat{\omega}\widehat{t})},\hspace{0.5em} \tu{or} \nonumber \\
        \zeta\,  \dvthat{\widehat{l}} + \kappa\, \widehat{l} = \varGamma_0 + \varGamma_\tu{A} \sin{(\widehat{\omega}\widehat{t})}.
        \label{eq:dimlessgove2}
\end{gather}
The above equation is a transformed dimensionless governing equation with $\zeta = 1/\ln{(\widehat{l}/2\widehat{d})}$ as the effective drag coefficient and $\kappa = \widehat{f}_\tu{wlc}/\widehat{l}^2$ as the effective spring force coefficient. This representation of the governing equation resembles the classical spring oscillator model \cite{tipler2007physics}, providing a direct comparison, while the right hand side of the equation is independent of the instantaneous extension ($\widehat{l}$) of the molecule. This results in $\varGamma_0$ and $\varGamma_\tu{A}$ being proportional only to the voltage variable. \Cref{Table_2} lists the voltage corresponding to a given value of $\varGamma$ for each condition. We note that since $\kappa$ itself depends on $\widehat{l}$ and is not a constant, the equation is not a linear oscillator. The response of the molecule is then characterized by its mean extension $l_0$, oscillation amplitude $l_\tu{A}$ and phase difference $\alpha$, discussed as follows.
\begin{table}[!ht]
  \centering
  \caption{Voltage corresponding to the dimensionless forcing $\varGamma$ for each condition. Since $\varGamma_0$ and $\varGamma_\mathrm{A}$ are proportional to voltage, other values follow by scaling, for example $\varGamma_0=13.36$ corresponds to $V_0=80$\,V for T4 DNA in 0.5x TBE.}
    \begin{tabular}{>{\centering\arraybackslash}p{11em}>{\centering\arraybackslash}p{5em} >{\centering\arraybackslash}p{5em}} \hline
    Solution & $\varGamma_0 \,\tu{or}\, \varGamma_\tu{A}$ & $V$ (V) \\ \hline
    T4-0.5x TBE & 3.34 & 20\\
    T4-0.5x TBE (Sucrose) & 3.17 & 20\\
    T4-0.05x TBE & 2.4 & 10\\ 
    $\lambda$-0.5x TBE & 1 & 20\\
    \hline
    \end{tabular}%
    \label{Table_2}
\end{table}

\begin{figure*}[!t]
    \centering
    \includegraphics[width=\linewidth]{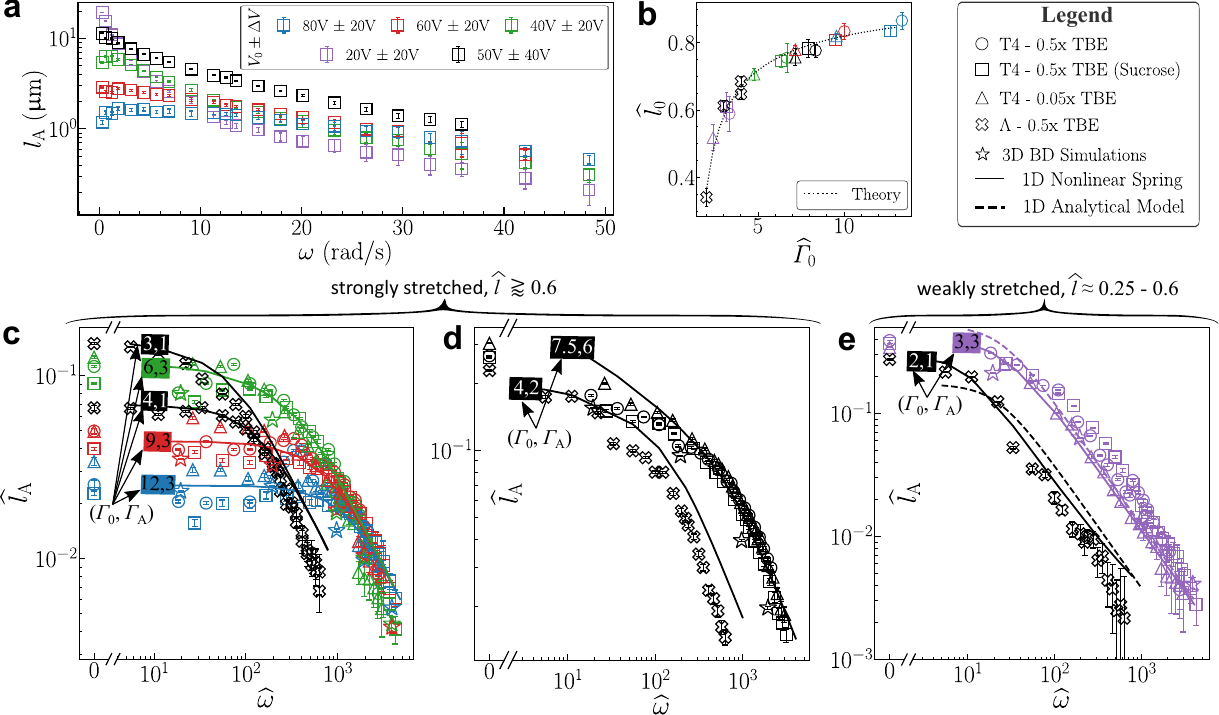}
    \caption{\textbf{Amplitude response of stretched DNA under sinusoidal forcing.} \textbf{a.} Oscillation amplitude $l_\tu{A}$ versus angular frequency $\omega$ for T4 DNA in 0.5x TBE with sucrose, at $V_0=20$--$80$\,V and $V_\tu{A}=20$\,V. \textbf{b.} Mean dimensionless extension recorded in experiments and predicted using theory from \Cref{eq:dimlessgove2} at steady-state. $\varGamma_0$ is the dimensionless applied steady-state force. \textbf{c--e.} Dimensionless amplitude $\widehat{l}_\tu{A}$ versus dimensionless angular frequency $\widehat{\omega}$. Colors denote the mean forcing $\varGamma_0$, and markers denote solution conditions and the Brownian dynamics model (see legend). For example, for T4 DNA in 0.5x TBE, blue, red, green and magenta correspond to $V_0=80$, 60, 40 and 20\,V respectively. Solid lines show numerical solutions of the 1D model and dashed lines show the analytical solution, \Cref{eq:lA}. Panels \textbf{c} and \textbf{d} show strongly stretched molecules ($\widehat{l}\gtrapprox0.6$) at small ($\varGamma_\tu{A} \approx 3$ for T4 and 1 for $\lambda$) and large ($\varGamma_\tu{A} \approx 6$ for T4 and 2 for $\lambda$) forcing amplitudes respectively. Panel \textbf{e} shows weakly stretched molecules ($\widehat{l}\approx0.25$--$0.6$). The dimensional plots from panels c--e are shown in \SI{4}.}
    \label{Figure_3}
\end{figure*}

\textit{Amplitude response --} \Cref{Figure_3}a shows the measured oscillation amplitude $l_\tu{A}$ of T4 DNA in 0.5x TBE with sucrose as a function of forcing frequency, for several mean voltages $V_0$ and at a fixed voltage amplitude $V_\mathrm{A}=20$ V. We can view this as the single-molecule analog of a dynamic mechanical analysis frequency sweep at several preloads. The amplitude plateaus at low frequency and decreases at high frequency, as expected for an overdamped oscillator in which viscous drag increasingly limits how closely the chain can follow the forcing \cite{10.1016/j.chaos.2008.07.048,tipler2007physics}. Increasing the preload lowers the plateau, indicating that the chain stiffens as it is stretched further. The plots of $l_\tu{A}$ versus $\omega$ for other solutions discussed in this work are shown in \SI{4}.

First, we consider the mean extension. Setting $\tu{d}\widehat{l}/\tu{d}\widehat{t}=0$ and $\varGamma_\tu{A}=0$ in \Cref{eq:dimlessgove2} gives the steady-state extension $\widehat{l}_{0}$ through the balance $\widehat{f}_\mathrm{wlc}(\widehat{l}=\widehat{l}_0)/\widehat{l}_0=\varGamma_0$, which agrees with the measured average of mean extension from experiments across all conditions (\Cref{Figure_3}b; see \SI{4} for the measured mean extensions from experiments across all conditions). For small oscillations about this mean, we can approximate the spring force as linear with effective spring and drag coefficients
\begin{equation}
    \kappa_\tu{eff} = \frac{\tu{d}(\kappa\widehat{l})}{\tu{d}\widehat{l}}\bigg|_{\widehat{l}_0} = \kappa(\widehat{l}_0) + \widehat{l}_0\,\kappa'(\widehat{l}_0)\,\,\tu{and}\,\,
    \zeta_0 = \frac{1}{\ln{(\widehat{l}_0/2\widehat{d})}}.
    \label{eq:kappaeff}
\end{equation}
The second term in $\kappa_\mathrm{eff}$ accounts for the change in $\kappa$ during the oscillation. It vanishes near $\widehat{l}_0\approx0.5$, where the change in $\kappa$ is minimal, and dominates in the strongly stretched regime (see \SI{3}). The steady-state solution of this linear oscillator gives the amplitude \cite{tipler2007physics}
\begin{equation}
    \widehat{l}_\tu{A} = \frac{\varGamma_\tu{A}}{\sqrt{\kappa_\tu{eff}^2 + (\zeta_0\,\widehat{\omega})^2}}.
    \label{eq:lA}
\end{equation}
At low frequencies, the amplitude plateaus at $\varGamma_\tu{A}/\kappa_\tu{eff}$, set by the elasticity of the chain. At high frequencies, the applied force reverses too quickly for the elasticity to act, and the amplitude is set by viscous drag alone, independent of the stiffness, $\widehat{l}_\tu{A}\approx \varGamma_\tu{A}/\zeta_0\,\widehat{\omega}$. The crossover between the two limits occurs at $\widehat{\omega}\approx \kappa_\tu{eff}/\zeta_0$. Since the worm-like chain stiffens sharply as it approaches full extension (\Cref{eq:fwlc}), $\kappa_\tu{eff}$ increases with $\varGamma_0$, which both lowers the plateau and shifts the crossover to higher frequencies, as seen in \Cref{Figure_3}a.

\Cref{Figure_3}c,d show the dimensionless amplitude $\widehat{l}_\tu{A}$ as a function of $\widehat{\omega}$ for strongly stretched molecules ($\widehat{l}\gtrapprox0.6$), at small and large forcing amplitudes respectively. When expressed using $\varGamma_0$ and $\varGamma_\tu{A}$, the amplitudes measured in different solutions collapse onto common frequency-response curves. Both the 1D model, solved numerically with $d=2$\,nm, and the BD model reproduce these curves across the full frequency range. Consistent with \Cref{eq:lA}, $\widehat{l}_\tu{A}$ decreases with increasing $\varGamma_0$ at fixed $\varGamma_\tu{A}$ and follows the drag-limited power law $\widehat{l}_\tu{A}\sim\widehat{\omega}^{-1}$ at high frequencies. In \Cref{Figure_3}d, a larger forcing amplitude produces a correspondingly larger response.

In the weakly stretched regime ($\widehat{l}\approx0.25$--$0.6$; \Cref{Figure_3}e), \Cref{eq:lA} can be evaluated with constant coefficients to give an analytical description of the full frequency response. Since the stiffness $\kappa_\mathrm{eff}$ varies across this range (\Cref{eq:kappaeff}), we instead use an effective spring constant representing the average stiffness over the range of extensions during oscillation. Averaging $\kappa=\widehat{f}_\mathrm{wlc}/\widehat{l}^2$ over $\widehat{l}=0.2-0.7$ gives $\overline{\kappa}_\tu{eff}\approx5.78$ (\SI{3}). The hydrodynamic diameter is similarly taken as constant, $d\approx0.3\sqrt{l_\tu{c}l_\tu{p}}$ corresponding to $\widehat{f}_\tu{wlc}\approx1.24$, with the drag coefficient evaluated at the mean extension. With $\kappa_\mathrm{eff}$ replaced by $\overline{\kappa}_\tu{eff}$ in \Cref{eq:lA}, the results agrees closely with both the 1D numerical solution and the experiments (\Cref{Figure_3}e). 

\begin{figure}[!t]
    \centering
    \includegraphics[width=\linewidth]{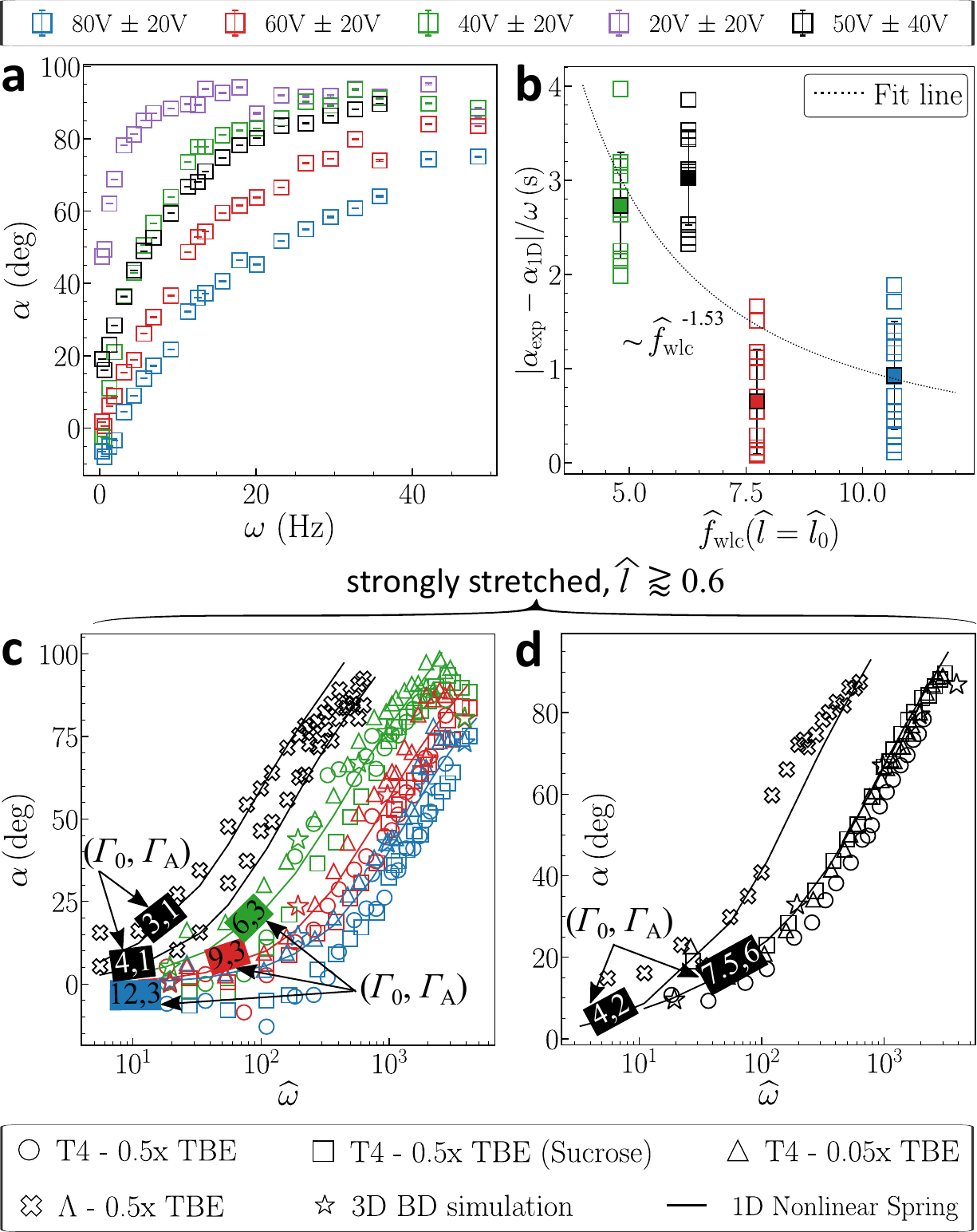}
    \caption{\textbf{Phase response of stretched DNA under sinusoidal external forcing.} \textbf{a.} Phase lag $\alpha$ between the applied voltage and the DNA extension versus the angular frequency $\omega$ for T4 DNA in 0.5x TBE with sucrose. \textbf{b.} Additional delay time, $|\alpha_\tu{exp}-\alpha_\tu{1D}|/\omega$, between the experimentally measured phase and that of the 1D model, versus the dimensionless tension at the mean extension, $\widehat{f}_\mathrm{wlc}(\widehat{l}=\widehat{l}_0)$. Open markers show individual measurements and filled markers their averages. The fit line is a power law with exponent $-3/2$ approximately. Only data with $\omega>10$ were used for this analysis, since $\widehat{f}_\tu{wlc}^{\,-3/2}$ can be approximated as constant about the mean $\widehat{l}=\widehat{l}_0$ only for small oscillations. \textbf{c,d.} $\alpha$ versus dimensionless angular frequency $\widehat{\omega}$ for strongly stretched molecules ($\widehat{l}\gtrapprox0.6$), at small ($\varGamma_\mathrm{A}\approx3$ for T4 and 1 for $\lambda$) and large ($\varGamma_\mathrm{A}\approx6$ for T4 and 2 for $\lambda$) forcing amplitudes respectively. Lines show the 1D model with the tension equilibration correction, \Cref{eq:alpha_corr}. Markers, lines and colors are as in \Cref{Figure_3}. Dimensional versions of panels c and d are shown in \SI{5}.}
    \label{Figure_4}
\end{figure}

\textit{Phase response --} The amplitude describes how far the chain moves in response to the forcing, whereas the phase difference $\alpha$ between the applied voltage and the extension describes when the chain moves. For small oscillations about a mean extension, the linearized model with $\kappa_\mathrm{eff}$ from \Cref{eq:kappaeff} gives $\tan\alpha = \zeta_0\,\widehat{\omega}/\kappa_\tu{eff}$ \cite{tipler2007physics}. Since $\kappa_\tu{eff}$ is positive at all extensions, this predicts $0^\circ\le\alpha<90^\circ$. This implies that without inertia, the chain always moves toward the extension set by the instantaneous force, so it can lag the forcing by at most a quarter period. The measured phase differences $\alpha$ remain within this bound and increase with frequency $\omega$, as expected (\Cref{Figure_4}a). The plots of $\alpha$ versus $\omega$ for other solutions discussed in this work are shown in \SI{5}.

The 1D model underpredicts the experimentally measured phase lag (\SI{6}), whereas the BD model reproduces it. The two models differ in how tension is distributed along the chain. The 1D model describes the chain by its extension alone, so the tension is uniform at every instant. In the BD model, each bead experiences its own drag, so changes in force propagate along the chain over a finite time with nonuniform tension while the chain adjusts. This suggests that the additional delay reflects the finite time required for tension to equilibrate along the chain backbone. To test this, we convert the discrepancy between the experimentally measured phase and the 1D model into a time difference, $|\alpha_\tu{exp}-\alpha_\tu{1D}|/\omega$. This difference decreases with the tension at the mean extension as a power law, $\sim \widehat{f}_\tu{wlc}^{\,-3/2}(\widehat{l}=\widehat{l}_0)$ (\Cref{Figure_4}b).

This dependence agrees with scaling predictions for tension propagation in a strongly stretched chain, as proposed by Brochard \etal\cite{10.1209/epl/i1999-00368-1}, for which the equilibration time decreases with tension as $\tau_f = \eta l_\tu{p}l_\tu{c}^2/4k_\tu{B}T\widehat{f}_\tu{wlc}^{3/2} = \tau/\pi \widehat{f}_\tu{wlc}^{3/2}$ \cite{10.1073/pnas.0812723106}. Thus, as a chain becomes more ``taut'', the tension within the chain equilibrates faster. To leading order, a finite equilibration time adds a phase $\sim \omega\tau_f$ to that predicted by the 1D model that employs uniform tension. In this scaling theory, $\tau_f$ is set by the theoretical chain relaxation time $\tau$. Here, we take this timescale from the relaxation experiments, in which the initial retraction of a stretched chain is itself governed by tension propagation \cite{10.1103/PhysRevLett.94.077804,10.1038/ncomms2790}. Replacing $\tau$ by $\beta\xi_1$, the shortest relaxation timescale in \Cref{Figure_2}a that governs relaxation from the strongly stretched state, gives the corrected phase
\begin{equation}
    \alpha = \alpha_{\tu{1D}} + \frac{\omega\, \beta \xi_1}{\pi\, \widehat{f}_\tu{wlc}^{3/2}},
    \label{eq:alpha_corr}
\end{equation}
in which $\widehat{f}_\tu{wlc}$ is evaluated at the mean extension $\widehat{l}_0$.

With this correction, the 1D model agrees with both the experiments and BD model for all strongly stretched conditions (\Cref{Figure_4}c,d). Therefore, the magnitude of the correction is set by the measured relaxation timescale and the extension-based chain tension. We restrict this comparison to strongly stretched chains, since the tension equilibration theory applies only to taut chains \cite{10.1209/epl/i1999-00368-1}.\\

\noindent\textbf{\large Discussion}\\
\indent In summary, we have characterized the frequency response of individual stretched DNA molecules subjected to sinusoidal forcing. By varying the contour length, ionic strength (persistence length) and solvent viscosity, we showed that the dimensionless oscillation amplitudes collapse onto common frequency response curves at equivalent dimensionless forcing strengths. A 1D damped nonlinear spring model combining worm-like chain elasticity with slender body drag captures this collapse, and agrees with 3D Brownian dynamics simulations of a bead-rod chain, while requiring only milliseconds to solve instead of hours. With the spring force linearized for small amplitude oscillations, the 1D model successfully predicts the amplitude to plateau at low frequency, where it is set by the chain stiffness, and decays as $\sim \widehat{\omega}^{-1}$ at high frequency, where it is limited by the viscous drag. In the weakly stretched regime for $\widehat{l}\approx0.25$--$0.6$, the linearized model with effective constant spring force and drag coefficients gives an analytical description of the full frequency response.

The phase response reveals physics that the amplitude alone does not. The measured phase difference in experiments exceed those predicted by the 1D model, which assumes the tension along the chain to equilibrate instantaneously, but are reproduced by the BD model, which resolves tension propagation along the chain. The additional phase delay decreases with tension, in a manner consistent with scaling predictions for tension propagation along the chain. The results indicate that the chain no longer responds as a single collective coordinate at higher forcing frequencies. Therefore, a simple model that treats the chain as a single extension coordinate is sufficient to predict the magnitude (amplitude) of the response, while the timing of the response (phase) carries a signature of the internal chain dynamics. This separation suggests that amplitude and phase measurements can serve as complementary probes of single-polymer mechanics.

This complementarity bears a close analogy to dynamic mechanical analysis, in which the amplitude and phase of deformation under periodic loading separate elastic energy storage from viscous dissipation. Varying the mean electrophoretic forcing probes the dynamic response at different extensions, analogous to dynamic measurements superimposed on a static preload in superposition rheology. At low frequencies the response is governed by the entropic elasticity of the chain, which stiffens sharply with extension, while at high frequencies it is limited by viscous drag. This provides a single-molecule perspective on how nonlinear entropic elasticity and viscous drag govern the dynamic response of polymers, and on the strain stiffening that arises when semiflexible polymers such as DNA are held under tension.

More broadly, the approach developed here provides a form of dynamic mechanical spectroscopy at the single-molecule level for worm-like chains and is not specific to DNA. Oscillatory forcing about a stretched state could be applied to other semiflexible biopolymers and filaments, such as actin or collagen, providing a means to measure their tension-dependent stiffness and internal relaxation directly. Extending the experiments to much higher forcing frequencies would allow further resolution of the tension equilibration timescale. These results may also inform the behavior of polymers and filaments in pulsatile and other unsteady flows \cite{10.1038/s41598-024-68971-x}, and in biological settings where filaments under tension are subjected to fluctuating or periodic forces \cite{10.1098/rsta.2024.0253}.\\

\noindent\textbf{\large Methods}\\
\indent Individual DNA molecules have been trapped and stretched at the stagnation point of planar elongational fields using both hydrodynamic \cite{10.1126/science.276.5321.2016,10.1126/science.281.5381.1335} and electrokinetic \cite{10.1103/PhysRevLett.120.188003,10.1021/acsmacrolett.0c00360} approaches, which are analogous to each other \cite{10.1103/PhysRevLett.76.3858}. We chose the electrokinetic approach because it provides a force field that is uniform across the channel depth and allows the field to be modulated rapidly without moving parts such as pumps or valves, making it well suited to oscillatory forcing. The channels were shallow, but deeper than the radius of gyration of the DNA, to limit confinement effects on chain conformation \cite{10.1103/PhysRevLett.80.2737}, while screening long-range intramolecular hydrodynamic interactions \cite{10.1103/PhysRevFluids.1.053301}.\\

\noindent \textbf{Single-molecule DNA experiments}\\
\indent \textit{Solutions --} T4 DNA (T4 GT7, Nippon Gene) and $\lambda$ DNA (cl857 Sam 7, Roche) were used at a concentration of 27.5\,$\upmu$g/l. The DNA molecules were stained with YOYO-1 iodide (491/509, Invitrogen) fluorescent dye at a dye-to-base-pair ratio of 1:4 in Tris-borate-EDTA buffer (TBE, UltraPure\textsuperscript{TM} $10\times$ TBE, Invitrogen) diluted to 0.5x or 0.05x, containing 4\% (v/v) 2-mercaptoethanol (M6250, Sigma Aldrich) and 1 (g/l) polyvinylpyrrolidone (MW 10,000, Sigma Aldrich). To increase the solution viscosity, 18\,wt\% sucrose (342.3 g/mol, $\geq$99.5\%, HPLC grade, Macklin) was added, which increased the viscosity by a factor of 1.6. The microfluidic channels were fabricated in polydimethylsiloxane (PDMS, Sylgard 184, Dow) by soft lithography and sealed with glass slides pretreated in 1M \ch{NaOH} for 1 hour. 

\textit{Imaging --} Fluorescence illumination was provided by a 490 nm light-emitting diode (M490L4, Thorlabs). Molecules were imaged on an inverted microscope (Eclipse Ti2-U, Nikon) with an infinity-corrected 60× oil-immersion objective (Plan Apo $\lambda$, Nikon), and recorded with a sCMOS camera (Prime 95B, Teledyne Photometrics) at 20 frames per second, with an exposure time of 45\,ms. We note that a similar setup at low cost can be built using the instructions and bill of materials provided by Nagalingam \etal\cite{10.1016/j.ohx.2023.e00415}. 

\textit{Voltage control and data acquisition --} Voltages were generated by an analog output card (PCIe-6738, National Instruments) and amplified by a home-built 100× voltage amplifier based on Apex PA79 operational amplifiers. A custom inline LabVIEW program calculated the centroid of the molecule from each camera frame and, using proportional feedback, computed the trapping voltage required to hold it at the stagnation point. This trapping voltage was added to the constant component of the stretching voltage. The oscillatory component was generated in parallel at an output sampling rate of 10 kS/s, so that its frequency was independent of the camera frame rate. The two components were output on separate channels of the output card and combined with a passive summing circuit, and this scheme was repeated for each of the four electrodes. For each frame, the program recorded the molecule extension $l$ and the phase of the oscillatory voltage. As described previously \cite{10.1039/d3lc00221g}, the platform automates the trapping and stretching of molecules. For this work, oscillatory stretching and frequency sweeps were added to the automated pipeline.

\textit{Data analysis --} Images were recorded at 20 fps with an exposure time of 45 ms. Each image averages the extension over its exposure and hence represents the middle of the exposure window, whereas the recorded voltage phase corresponds to the start of the exposure. Therefore, the measured phase lag was corrected by subtracting $\omega \times\tu{exposure time}/2$. Before averaging, the trajectories (\Cref{Figure_1}e) were aligned using the phase of the applied voltage.\\

\noindent \textbf{One-dimensional (1D) damped nonlinear spring model}\\
\indent The parameters of the 1D model were calibrated using the steady-state stretching of molecules under a constant applied voltage $V$ ($\omega = 0$, $f_\tu{e}\neq0$). Independent voltages $V_1$ to $V_4$ applied to the four reservoirs generate a planar elongational electric field with field gradient per unit voltage $\dot{E}_\tu{v}$ along the $x$-direction. The corresponding strain rate experienced by charged molecules is $\dot{\epsilon} = \mu \dot{E}_\tu{v} V$ \cite{10.1103/PhysRevLett.76.3858}, where $\mu$ is the electrophoretic mobility. Near the stagnation point, the local electric field along the elongational axis is $E(x) = V \dot{E}_\tu{v} x$, where $x$ is the distance from the stagnation point. Assuming the chain is uniformly stretched to an extension $l$, the electrophoretic force on a differential element is calculated as $\tu{d}f_\tu{e} = q (l_\tu{c}/l)\, V \dot{E}_\tu{v} x \, \tu{d}x$, where $q$ is the effective charge per unit contour length. Upon integration, the total force acting on one half of the chain,
\begin{equation}
    f_\tu{e} = \int_0^{l/2} \tu{d}f_\tu{e} = \frac{V \dot{E}_\tu{v}\, q\, l\, l_\tu{c}}{8}.
    \label{eq:fe}
\end{equation}
At steady-state, with Brownian fluctuations averaged out, this tension is balanced by the entropic restoring force of the chain, 
\begin{equation}
    f_\tu{wlc}=f_\tu{e}.
    \label{eq:stdy}
\end{equation}

\begin{figure}[!ht]
    \centering
    \includegraphics[width=0.9\linewidth]{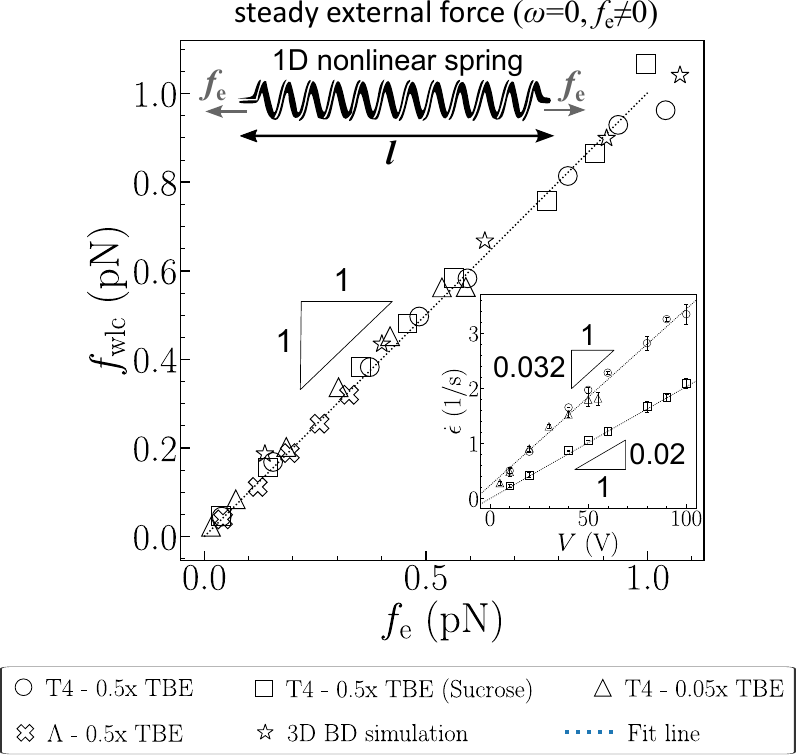}
    \caption{\textbf{DNA under steady forcing.} Worm-like chain tension $f_\tu{wlc}$ (\Cref{eq:fwlc}) versus the electrophoretic force $f_\tu{e}$ (\Cref{eq:fe}) for $V_3=V_4$ between 0 and 120\,V, for experiments in different solutions and for the Brownian dynamics model (see legend). The schematic shows the one-dimensional nonlinear spring representing $f_\tu{wlc}$. Inset: strain rate $\dot{\epsilon}$ measured from the velocities of coiled DNA molecules at different applied voltages. The ratio of $\dot{\epsilon}/V$ without and with sucrose is 1.6, consistent with the increase in solution viscosity. Error bars represent standard deviations.}
    \label{Methods}
\end{figure}
\Cref{Methods} shows the tension in DNA inferred from the experiments using \Cref{eq:fwlc,eq:fe,eq:stdy}. The effective charge per unit length was estimated from Manning counterion condensation theory as $q = 2.24\times10^{-10}$\,Cm$^{-1}$ \cite{10.1017/S0033583500002031}, and $l_\tu{p}$ was calculated using the empirical formula proposed by Dobrynin \cite{10.1021/ma061030a}. With $V$ as the imposed experimental parameter and $l$ as the measured extension, we determined $\dot{E}_\tu{v}$ and $l_\tu{c}$ by fitting \Cref{eq:stdy} to all experimental data points, using a single value of $\dot{E}_\tu{v}$ for all solution conditions. The fitted value of $\dot{E}_\tu{v}$ is $7.2\times10^{4}$\,m$^{-2}$. Since $q$ and $\dot{E}_\tu{v}$ enter \Cref{eq:fe} only as a product, this should be regarded as an effective value, which also absorbs the hydrodynamic retardation by diffuse counterions, not captured by the Manning theory. The fitted parameters for each solution are reported in \Cref{Table_1}. The addition of sucrose increases the solution viscosity by a factor of 1.6 relative to the value of 0.9\,mPa\,s without sucrose, consistent with the measured ratio of strain rates (\Cref{Methods}, inset). For both T4 and $\lambda$ DNA, the fitted contour lengths exceed the values for unstained DNA by roughly 30--40\%, consistent with the lengthening caused by YOYO-1 intercalation reported by Kundukad \etal\ \cite{10.1039/c4sm02025a}.\\
\begin{table}[!t]
  \centering
  \caption{Estimated DNA parameter values for the persistence length ($l_\tu{p}$) and contour length ($l_\tu{c}$) when tested under strain rates $\dot{\epsilon}\in (0.2,3.5)$\,s$^{-1}$. For $\lambda$ DNA, dimeric concatemer were used.}
    \begin{tabular}{>{\centering\arraybackslash}p{11em}>{\centering\arraybackslash}p{5em} >{\centering\arraybackslash}p{5em}} \hline
    Solution & $l_\tu{p}$ (nm) & $l_\tu{c}$ ($\upmu$m) \\ \hline
    T4-0.5x TBE & 56.78 & 77.5\\
    T4-0.5x TBE (Sucrose) & 56.78 & 75.5\\
    T4-0.05x TBE & 77.24 & 79.5\\ 
    $\lambda$-0.5x TBE & 56.78 & 42.5\\
    \hline
    \end{tabular}%
    \label{Table_1}
\end{table} 

\noindent \textbf{Three-dimensional (3D) Brownian dynamics simulation model}\\ 
\indent DNA is modeled as a semiflexible worm-like chain \cite{10.1002/recl.19490681203} represented by $N$ beads connected by rigid rods of length $l_\mathrm{r}$. The resolution of the model is set by the number of rods per Kuhn length, $2l_\mathrm{p}/l_\mathrm{r}$. The representation becomes more accurate as this number increases, but at greater computational cost, so it is chosen as the smallest value that gives reliable results.

The bead dynamics are governed by electrostatic, bending, excluded volume, constraint and Brownian forces, together with viscous drag. The model is free-draining, so hydrodynamic interactions between beads are neglected. Electrostatic interactions between DNA segments are described by a screened Debye-H\"uckel potential \cite{10.1002/bip.360350304,10.1016/S0006-3495(94)80732-5}, giving the force on bead $i$
\begin{equation}
    \va{F}^\tu{elec}_i = - \frac{\nu^2 l_\tu{r}^2}{\lambda^2 4 \pi \varepsilon} \sum^N_{i\neq j} \left\{\frac{\exp(-r_{ji}/\lambda_\tu{D})}{r_{ji}^2} \left( 1+\frac{r_{ji}}{\lambda_D} \right) \frac{\va{r}_{ji}}{r_{ji}}\right\},
    \label{F_elec eqn}
\end{equation}
where $\varepsilon$ is the permittivity of water, $\lambda_\tu{D}$ is the Debye length, $\va{r}_{ji}$ is the position of bead $j$ relative to bead $i$, $r_{ji}=|\va{r}_{ji}|$, and $\lambda=1$ is the number of point charges placed on
each rod \cite{10.1529/biophysj.105.074682}. The effective linear charge density $\nu$ is chosen so that this expression reproduces the interaction between finite charged rods obtained from Poisson-Boltzmann theory \cite{10.1016/S0006-3495(74)85919-9,10.1002/bip.1977.360160705}. For the concentration of monovalent ions studied in this work at 0.5x TBE, $\nu = 2.43 \,\tu{e/nm}$ \cite{10.1021/j100151a057} and $\lambda_\tu{D} = 3.07 \,\tu{nm}$ \cite{10.1006/jcph.1997.5765}, with reference to $[\tu{Na}^+] = 10\,\tu{mM}$. While we used both 32.3\,mM (0.5x TBE) and 3.8\,mM (0.05x TBE) ionic strengths for experiments in this work, the simulations were performed with a value in between and was available in literature \cite{10.1002/bip.360350304}. Electrostatic interactions are truncated at a cutoff distance of $12\lambda_\mathrm{D}$.

The bending force on bead $i$ is \cite{hal-00924263,10.1021/ma00155a019}
\begin{multline}
    \va{F}^\tu{b}_i = \frac{k_\tu{B}T}{l_\tu{r}}\Bigr[\underbrace{g_{i-1} \vu{l}_{i-2} }_{F^\tu{b,I}_i}
    + g_{i} \underbrace{(\vu{l}_{i} - \vu{l}_{i-1})}_{F^\tu{b,II}_i} - g_{i+1} \underbrace{\vu{l}_{i+1}}_{F^\tu{b,III}_i}\Bigr],
    \label{F_b eqn}
\end{multline}
where $\vu{l}_i = \va{l}_i/\abs{\va{l}_i}$ is the unit vector along the rod between beads $i$ and $i+1$. All three terms apply for $i\in[3,N-2]$, while only the terms that exist are retained for $i\in\{1,2,N-1,N\}$. Here, $g_i$ is the conformation-dependent bending coefficient, corrected for the metric force arising from the constrained bond lengths \cite{10.1063/1.1428747}. The underlying bending coefficient $g$ is determined using the approach by Frank-Kamenetskii \etal\cite{10.1080/07391102.1985.10507616}, see \SI{1}. That study found $2l_\mathrm{p}/l_\mathrm{r} \geq 10$ necessary to reproduce DNA conformations reliably, which results in $l_\tu{r} \leq 10\,\tu{nm}$, with $l_\tu{p} = 50\,\tu{nm}$ at monovalent ion concentrations of 10\,mM \cite{10.1103/PhysRevLett.122.028102}. Therefore, we chose $l_\tu{r}= 10\,\tu{nm}$ for our work. 

To prevent rods from passing through one another, a short-range excluded volume repulsion is included \cite{10.1529/biophysj.105.074682},
\begin{equation}
\va{F}^\tu{ev}_i = 
\begin{cases}
  - \sum\limits^N_{i\neq j} \phi \frac{\va{r}_{ji}}{r_{ji}} & \text{if $r_{ji}<2$\,nm} \\
  0 & \text{otherwise}.
\end{cases}
\label{F_ev eqn}
\end{equation}
For $\phi = 35\, \tu{pN}$ the frequency of segment passing scenario was reported to be $< 10^{-7}$ per step in simulation \cite{10.1073/pnas.98.3.968}. Since the electrostatic repulsion between the segments are very strong, the chances of $r_{ji}$ becoming smaller than $2\,\tu{nm}$ (the cross-sectional diameter of double-stranded DNA) is very rare.

The rod lengths are held fixed by constraint forces, written in terms of the tension $\sigma_i$ in each rod,
\begin{equation}
\va{F}^\tu{c}_i = 
\begin{cases}
\sigma_i \vu{l}_i - \sigma_{i-1} \vu{l}_{i-1} \hspace{0.1em} & \text{for $i\in [2,N-1]$} \\
\sigma_i \vu{l}_i\,\,\&\, -\sigma_{i-1} \vu{l}_{i-1} & \text{for $i = \{1, N\}$ respectively}.
\end{cases}
\label{F_c eqn}
\end{equation}

The Brownian force satisfies the fluctuation–dissipation theorem \cite{10.1007/978-1-4020-3286-8_140},
\begin{equation}
    <\va{F}^\tu{br}_i> = 0 \hspace{0.4em}\tu{and}\hspace{0.2em} <\va{F}^\tu{br}_i\, \va{F}^\tu{br}_j> = \frac{2k_\tu{B}^2T^2\gamma_\tu{b}\delta_{ij}}{\Delta t} \vb{I},
\end{equation}
where $\gamma_\tu{b}$ is the inverse of the bead's diffusion coefficient, $\delta_{ij}$ is Kronecker delta, $\Delta t$ is simulation time step, and $\vb{I}$ is the identity matrix. Each Cartesian component is sampled as $k_\tu{B}T\, p\, \sqrt{6\gamma_\tu{b}/\Delta t}$, with $p$ uniformly distributed on $[-1,1]$, which has the required variance.

The parameter $\gamma_\mathrm{b}$ is the inverse of the bead diffusion coefficient $D$, so that the bead friction coefficient is $\gamma_\mathrm{b}k_\mathrm{B}T$. The effective bead diameter $a$, chosen so that each bead has the same drag as the segment of DNA it represents, is \cite{10.1063/1.447827}, $a = l_\tu{r}/(\ln(l_\tu{r}/a_0) + C)$, with $C=0.312 + 0.565 a_0/l_\tu{r} - 0.1 a_0^2/l_\tu{r}^2$ and $a_0 = 2$\,nm. The diffusion coefficient follows from the Stokes–Einstein relation, $D = k_\mathrm{B}T/(3\pi\eta a)$ \cite{10.1002/smll.202304670}, and the time step is $\Delta t = 5\times 10^{-4}\, l_\mathrm{r}^2 \gamma_\mathrm{b}$ \cite{10.1021/acs.macromol.0c01322}.

The assorted force is
\begin{equation}
    \va{F}^\tu{asstd}_i = \va{F}^\tu{elec}_i + \va{F}^\tu{b}_i + \va{F}^\tu{ev}_i + \va{F}^\tu{c}_i + \va{F}^\tu{br}_i.
\end{equation}
The external force on each bead representing the electrophoretic force in the planar elongational field, $\va{F}^\mathrm{e}_i$, was added such that $\sum\limits_{x_i>0} F^\mathrm{e}_{i,x} = f_\tu{e}$ or $\sum\limits_{x_i<0} F^\mathrm{e}_{i,x} = -f_\tu{e}$. With $f_l$ as the coefficient of linear force along the $x$-axis (elongational axis), we get $F^\mathrm{e}_{i,x} = f_l x_i$, where $x_i$ is the position of the $i^\tu{th}$ bead. The $f_l$ was varied to subject the chain to various $f_\tu{e}$. Under sinusoidal forcing, $f_l$ was varied sinusoidally about its mean value. \noindent \Cref{Methods} illustrates the results from BD simulation under steady (constant) forcing. To compare the simulations with \Cref{eq:stdy}, the total external force on one half of the chain is set to $1.3 \,f_\mathrm{e}$. The factor of 1.3 was determined once, by matching the simulated steady-state extension to \Cref{eq:stdy}, and a single value describes the simulations across all extensions studied (\Cref{Methods}). It accounts for the differences between the discretized bead-rod chain and the continuous worm-like chain from \Cref{eq:fwlc}. The same factor is used for all simulations performed in this work.

Throughout this work, for data generation, the bead-rod chain was simulated with $N=300$, $l_\tu{r}$ = 10\,nm and $l_\tu{p}$ = 50\,nm. This corresponds to a DNA with a contour length of $3\,\upmu$m. Each data point analyzed from simulation is an average of 20 individual trials. For steady forcing conditions, the chains were simulated until the change in its length were no longer significant. For the sinusoidal forcing, the number of oscillations simulated varied based on the frequency. For example, the simulations for the lowest frequency of 10\,Hz (in simulation environment) were performed for 2.5 oscillations and ran for $40-50$\,hours. The simulations for the highest frequency of 2000\,Hz (in simulation environment) were performed for 40 oscillations and ran for $\approx 4$\,hours. The simulation was coded in Fortran 90/95 and was performed using AMD EPYC-Milan Processor on National Supercomputing Centre, Singapore (NSCC) server.\\

\noindent\textbf{\large Data availability}\\
\indent All raw data and coding supporting the data reported in this study are available from the corresponding author upon request.\\

\noindent\textbf{\large Acknowledgments}\\
\indent This work was supported by the National University of Singapore Presidential Young Professorship start-up grant (Grant No. A-0010260-00-00). The computational work was fully performed on resources from the National Supercomputing Centre, Singapore (NSCC). We thank our laboratory technologist Ms. Sandy Khoh for her support with the procurement of lab equipment and materials.\\

\noindent\textbf{\large Author contributions}\\
\indent All authors conceived the study. N.N. performed the experiments and Brownian dynamics simulations. N.N. and B.W.S. analyzed the data and wrote the manuscript. Z.O. set up the experiments and developed the LabVIEW program. All authors reviewed and edited the manuscript.\\

\noindent\textbf{\large Competing interests}\\
\indent The authors declare no conflict of interest.

\bibliographystyle{apsrev4-2}
\bibliography{refs}

\end{document}



\title{Dynamic Mechanics of Single-Polymer Chains Under Forced Sinusoidal Oscillation}

\author{Nagaraj Nagalingam}
\affiliation{Department of Chemical and Biomolecular Engineering, National University of Singapore, Singapore 117585}
\author{Zi-En Ooi}
\affiliation{Home Team Science and Technology Agency (HTX), 1 Stars Avenue, Singapore 138507}
\author{Beatrice W. Soh}
\email{bwysoh@nus.edu.sg}
\affiliation{Department of Chemical and Biomolecular Engineering, National University of Singapore, Singapore 117585} 

\date{\today}

\maketitle

\onecolumngrid 
\tableofcontents
\clearpage
\twocolumngrid

\section{3-dimensional (3D) Brownian dynamics simulation method}
\subsection{Solution procedure}
The Langevin equation was solved using the predictor–corrector type algorithm suggested by Liu \cite{10.1063/1.456389}. The predictor–corrector algorithm is adapted to minimize the error that would otherwise emerge due to change in rod length during simulation. In the predictor step, we calculated the unconstrained ($\va{F}^\tu{c}_i=0$) movement such that,
\begin{equation}
    \va{r}^*_i = \va{r}_i(t) + \frac{\Delta t}{\gamma_\tu{b} k_\tu{B} T}(\va{F}^\tu{elec}_i + \va{F}^\tu{b}_i + \va{F}^\tu{ev}_i + \va{F}^\tu{br}_i + \va{F}^\tu{e}_i).
\end{equation}
Thereafter, the bead position vector at the next time step was obtained as,
\begin{equation}
    \va{r}_i(t+\Delta t) = \va{r}_i^* + \frac{\Delta t}{\gamma_\tu{b} k_\tu{B} T} \va{F}_i^\tu{c}.
    \label{r@tdt}
\end{equation}
The condition of constant $l_\tu{r}$ at all times was enforced by calculating the appropriate values of $\va{F}_i^\tu{c}$ solved for using the Newton's method \cite{10.1016/S0377-0257(02)00132-5}. The constant rod length at all time steps is expressed as,
\begin{equation}
    \abs{\va{r}_{i+1} - \va{r}_i} - l_\tu{r} = 0, \hspace{1em} i \in [1,N-1]. 
\end{equation}

By combining the above equation with the equation for $\va{F}^\tu{c}_i$ in the Methods section and \Cref{r@tdt}, we arrive at \cite{10.1016/S0377-0257(02)00132-5},
\begin{multline}
F_i(\sigma) \equiv (2 \Delta t) \va{m}_i \vdot (\sigma_{i-1} \vu{l}_{i-1} -2 \sigma_{i} \vu{l}_{i} + \sigma_{i+1} \vu{l}_{i+1}) \\
+ (\sigma_{i-1} \vu{l}_{i-1} -2 \sigma_{i} \vu{l}_{i} + \sigma_{i+1} \vu{l}_{i+1})^2 (\Delta t)^2
+ \va{m}_i\vdot\va{m}_i - l^2_\tu{r} = 0,
\label{F_i}
\end{multline}
where $\va{m}_i = \va{r}_{i+1}^* - \va{r}_i^*$. The above equation is solved using the damped Newton's method as \cite{Epureanu1998},
\begin{equation}
    \bm{\upsigma}^\tu{new} = \bm{\upsigma}^\tu{old} - \frac{2}{2^s} \vb{J}^{-1}(\bm{\upsigma}^\tu{old}) \vdot \vb{F}(\bm{\upsigma}^\tu{old}).
    \label{sigmanew}
\end{equation}
where $\bm{\upsigma} = \{\sigma_1,\sigma_2,...,\sigma_{N-1}\}$ and $\vb{F} = \{F_1,F_2,...,F_{N-1}\}$ are the vectors of tension variables and $F_i(\sigma)$, respectively. $\vb{J}^{-1}$ is the inverse of the Jacobian matrix, $\vb{J} = \partial\vb{F} / \partial\bm{\upsigma}$. The value $2$ is included in the equation to account for the possibility of two identical roots to exist due to the quadratic nature of \Cref{F_i}. The value of $s$ is increased in steps of $1$ starting from $0$ until the criterion $\vb{F}(\bm{\upsigma}^\tu{new}) < \vb{F}(\bm{\upsigma}^\tu{old})$ is satisfied. Then \Cref{sigmanew} is iterated until $\abs{\bm{\upsigma}^\tu{new}-\bm{\upsigma}^\tu{old}}< 10^{-6}$.

\subsection{Estimation of $g$ - bending force coefficient}
\begin{figure}[!ht]
    \centering
    \includegraphics[width=0.8\linewidth]{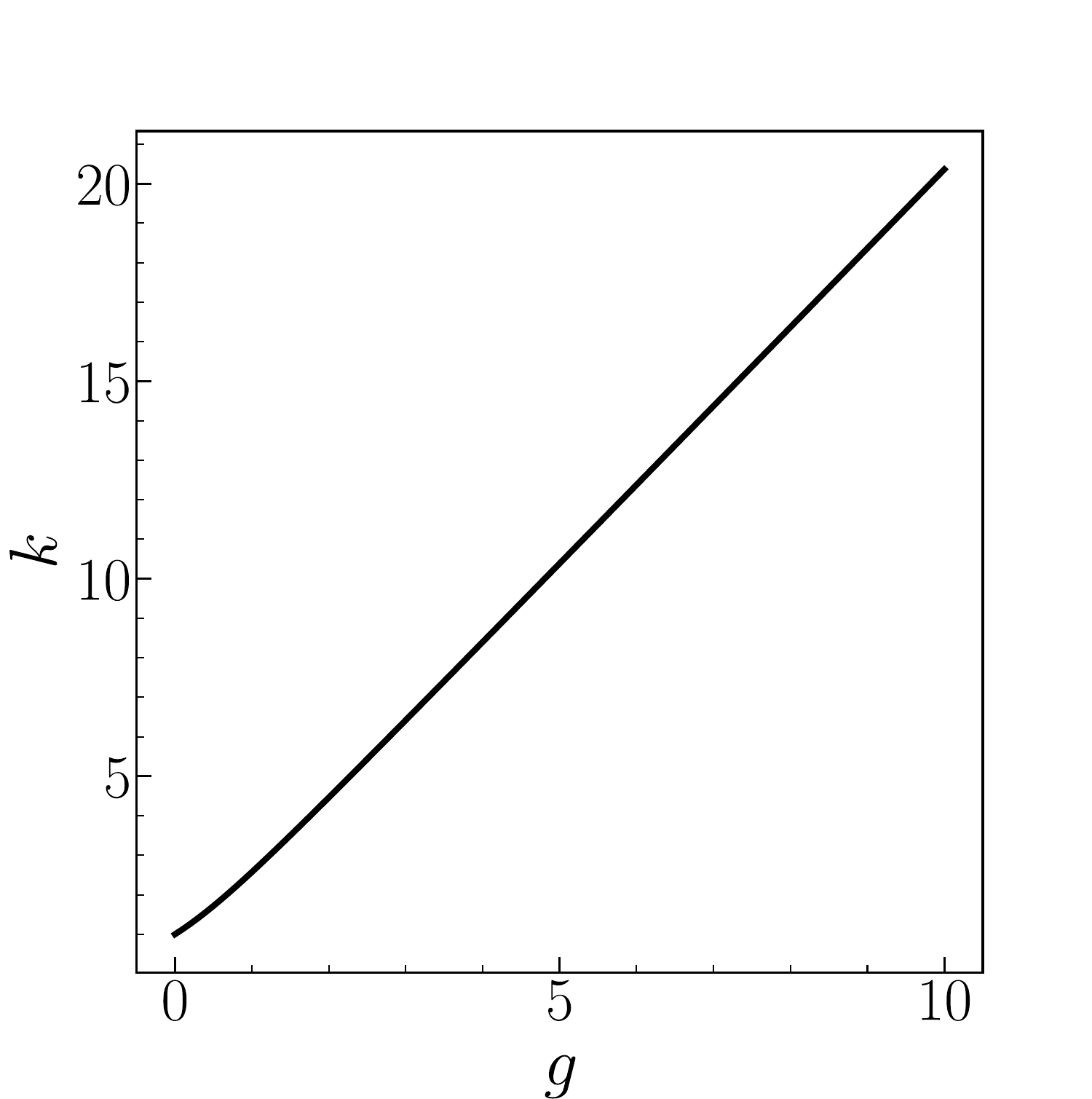}
    \caption{Number of rods per Kuhn segment ($k$) versus bending force coefficient ($g$).}
    \label{SI_gvsk}
\end{figure}

The number of rods per Kuhn segment is expressed as,
\begin{equation}
    k = \frac{1+<cos(\theta)>}{1-<cos(\theta)>}
\end{equation}
where $\theta$ is the angular displacement between adjacent rods and,
\begin{equation}
    <\cos(\theta)>  = \frac{\int_0^\pi cos(\theta) \sin(\theta) \exp(-g\theta^2/2) \tu{d}\theta} {\int_0^\pi \sin(\theta) \exp(-g\theta^2/2) \tu{d}\theta}.
\end{equation}
The relation between $k$ and $g$ obtained using the above equations is plotted in \Cref{SI_gvsk}.


\clearpage
\onecolumngrid 
\section{$x/\ln\,x$ approximation}
\begin{figure*}[!ht]
    \centering
    \includegraphics[width=\linewidth]{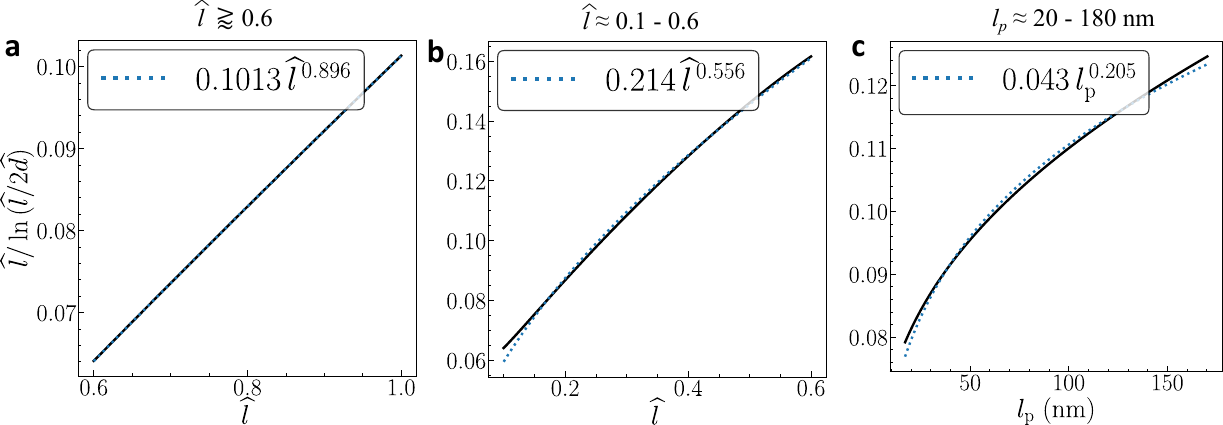}
    \caption{\textbf{a-c.} Power law approximations upon solving to the drag force parameter. In panels \textbf{b} and \textbf{c}, $\widehat{d} = \sqrt{0.25\, l_\tu{p}/[l_\tu{c}\, (1.5+\widehat{f}_\tu{wlc})]}$. In panel \textbf{c}, $\widehat{l}=0.25$ - the lowest value observed in experiments, we change the persistence length in the range 20 to 180\,nm and estimate the power law.}
    \label{SI_powerlaw}
\end{figure*}

The governing equation in dimensional form for force-free condition in the main text is 
\begin{equation}
    \frac{\pi \eta l_\tu{p} l}{4 k_\tu{B} T \ln{(l/2d)}}  \dvt{l} + \left[ \frac{1}{4(1-l/l_\tu{c})^2} - \frac{1}{4} + \frac{l}{l_\tu{c}} \right] = 0.
\end{equation}
\Cref{SI_powerlaw}a-c shows the approximate solution to the dimensionless drag parameter $\widehat{l}/\ln{(\widehat{l}/2\widehat{d})}$. Therefore, the solution to the  parameter $l/\ln{(l/2d)}$ can be represented as $C l_\tu{p}^m l^n$, where $C$ is a constant and $m,n$ are the scaling powers. Rewriting the above equation,
\begin{equation}
    \frac{\pi \eta C l_\tu{p}^{m+1} l^n}{4 k_\tu{B} T}  \dvt{l} + \left[ \frac{1}{4(1-l/l_\tu{c})^2} - \frac{1}{4} + \frac{l}{l_\tu{c}} \right] = 0.
\end{equation}

For strongly stretched condition ($0.6\lessapprox\widehat{l}$), $m=0$ and $n=0.896$. Similarly, for weakly stretched condition ($\widehat{l}\approx0.1-0.6$), $m=0.2$ and $n=0.556$. We can combine both the conditions and thereby average the values as, $\overline{m}=0.72$ and $\overline{n}=0.1$. Non-dimensionalizing the above equation except for time,
\begin{equation}
    \left(\frac{\pi \eta C l_\tu{p}^{\overline{m}+1} l_\tu{c}^{\overline{n}+1}}{4 k_\tu{B} T}\right)\, \widehat{l}^{\overline{n}}\, \frac{\tu{d}\widehat{l}}{\tu{d}t} + \widehat{f}_\tu{wlc} = 0.
\end{equation}
where the parameter within the parenthesis has the unit of time and is therefore used to scale the time. Thus, the time axis in Fig.\,2a of the main text is scaled with 
\begin{equation}
    \beta=\eta l_\tu{p}^{1.1}l_\tu{c}^{1.72}/k_\tu{B}T,
\end{equation}
ignoring all the constants.

\clearpage
\section{The spring force parameters}
The stiffness $\kappa_\mathrm{eff}$ varies across the weakly stretched range, so the analytical model uses representative averages over $\widehat{l}=0.2-0.7$ as, $\int_{0.2}^{0.7} (\widehat{f}_\tu{wlc} \tu{d}\widehat{l})/0.5 = 1.24$ and $\int_{0.2}^{0.7} (\widehat{f}_\tu{wlc}/\widehat{l}^2 \tu{d}\widehat{l})/0.5 = 5.78$, respectively. Since now $\widehat{f}_\tu{wlc}\approx 1.24$, therefore the $d$ can be approximated as a constant by substituting this value in $d\approx \sqrt{0.25\, l_\tu{c} l_\tu{p}/(1.5+\widehat{f}_\tu{wlc})} = 0.3\sqrt{l_\tu{c}l_\tu{p}}$, within this weakly stretched region. 
\begin{figure}[!ht]
    \centering
    \includegraphics[width=0.7\linewidth]{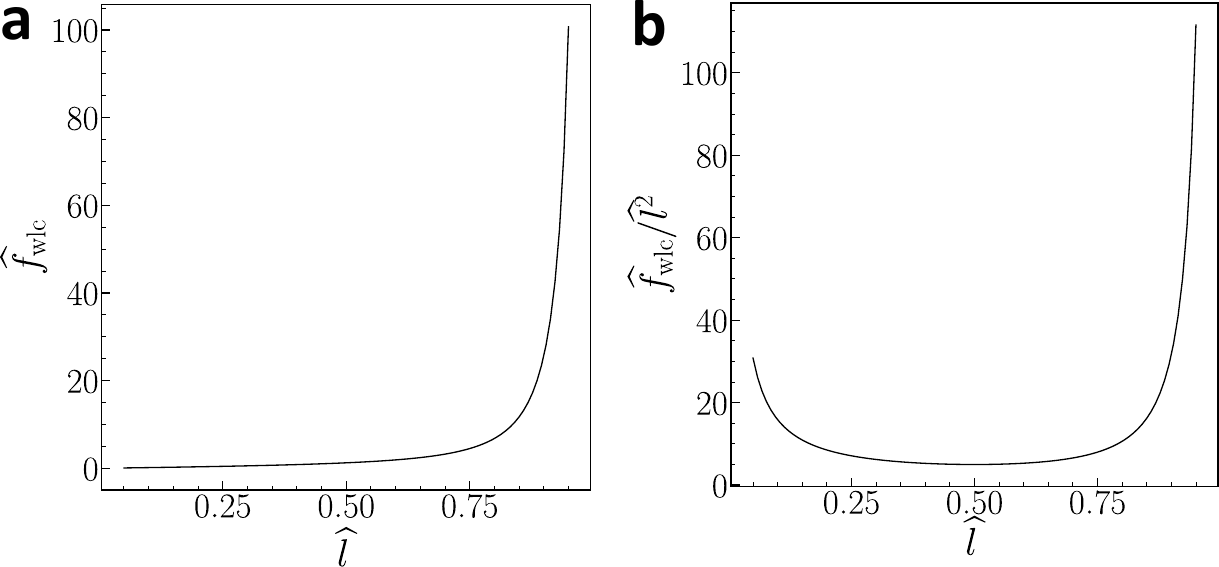}
    \caption{\textbf{a.} Dimensionless spring force ($\widehat{f}_\tu{wlc}$) versus  dimensionless extension ($\widehat{l}$). \textbf{b.} Dimensionless spring force from the transformed governing equation ($\widehat{f}_\tu{wlc}/\widehat{l}^2$) versus dimensionless extension ($\widehat{l}$).}
    \label{SI_approx}
\end{figure}

\clearpage
\section{The dimensional extensions}
\begin{figure*}[!ht]
    \centering
    \includegraphics[width=\linewidth]{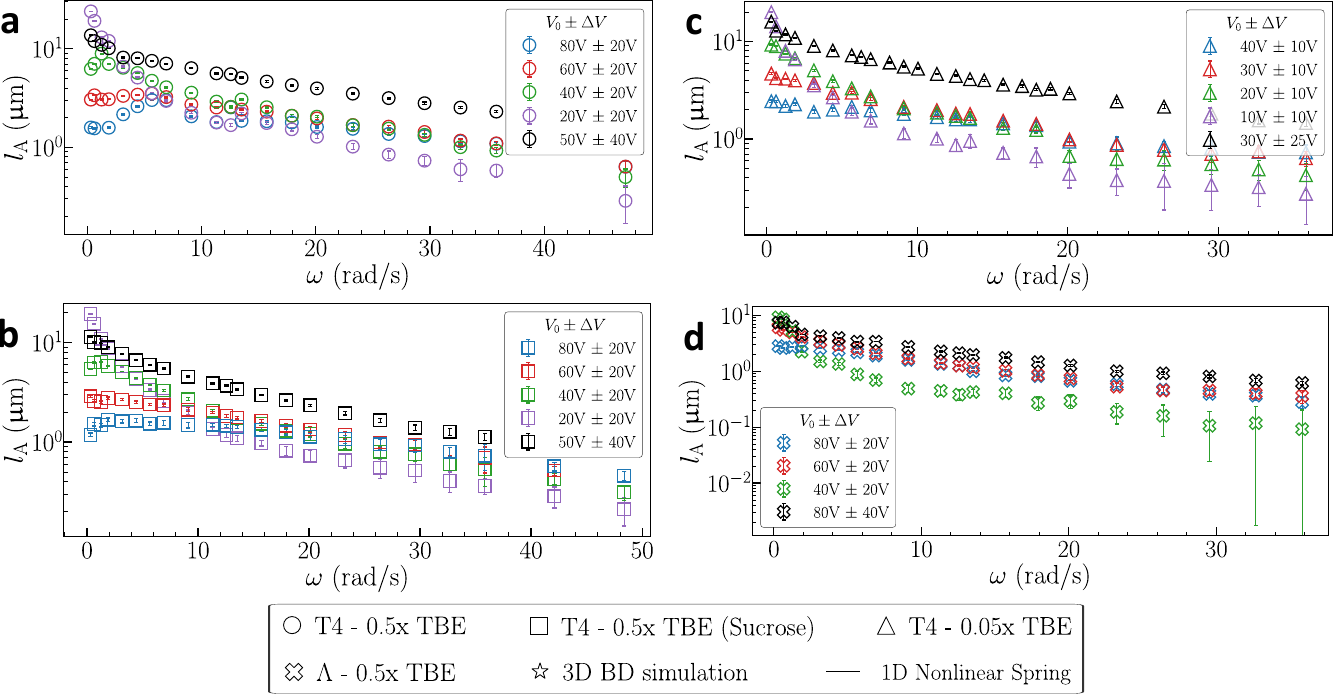}
    \caption{\textbf{a-d.} Amplitude ($l_\tu{A}$) versus angular frequency ($\omega$) recorded in experiments.}
    \label{SI_amplitude}
\end{figure*}

\begin{figure*}[!ht]
    \centering
    \includegraphics[width=\linewidth]{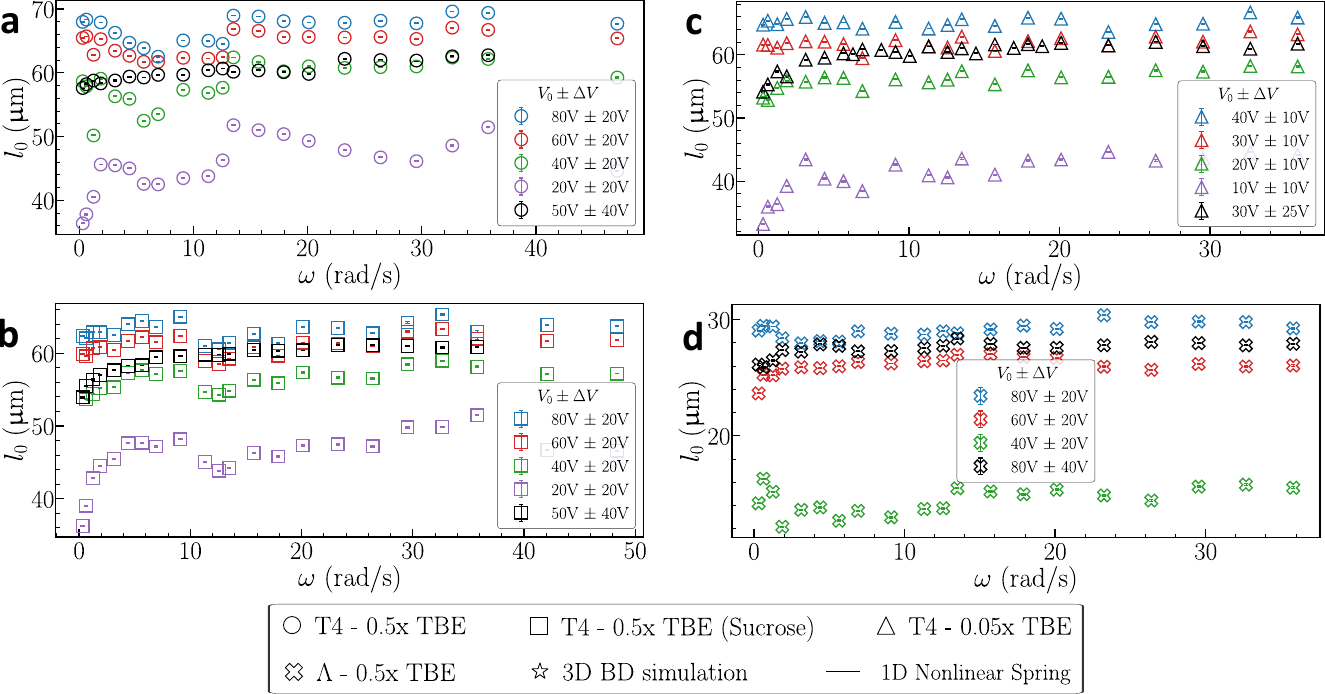}
    \caption{\textbf{a-d.} Mean extension ($l_0$) versus angular frequency ($\omega$) recorded in experiments.}
    \label{SI_mean}
\end{figure*}

The plots of $l_\tu{A}$ versus $\omega$ for all solution conditions discussed in this work are shown in \Cref{SI_amplitude}. Similarly, the plots of $l_0$ versus $\omega$ for all solution conditions discussed in this work are shown in \Cref{SI_mean}.

\clearpage
\section{The dimensional phase lags}
\begin{figure*}[!ht]
    \centering
    \includegraphics[width=0.7\linewidth]{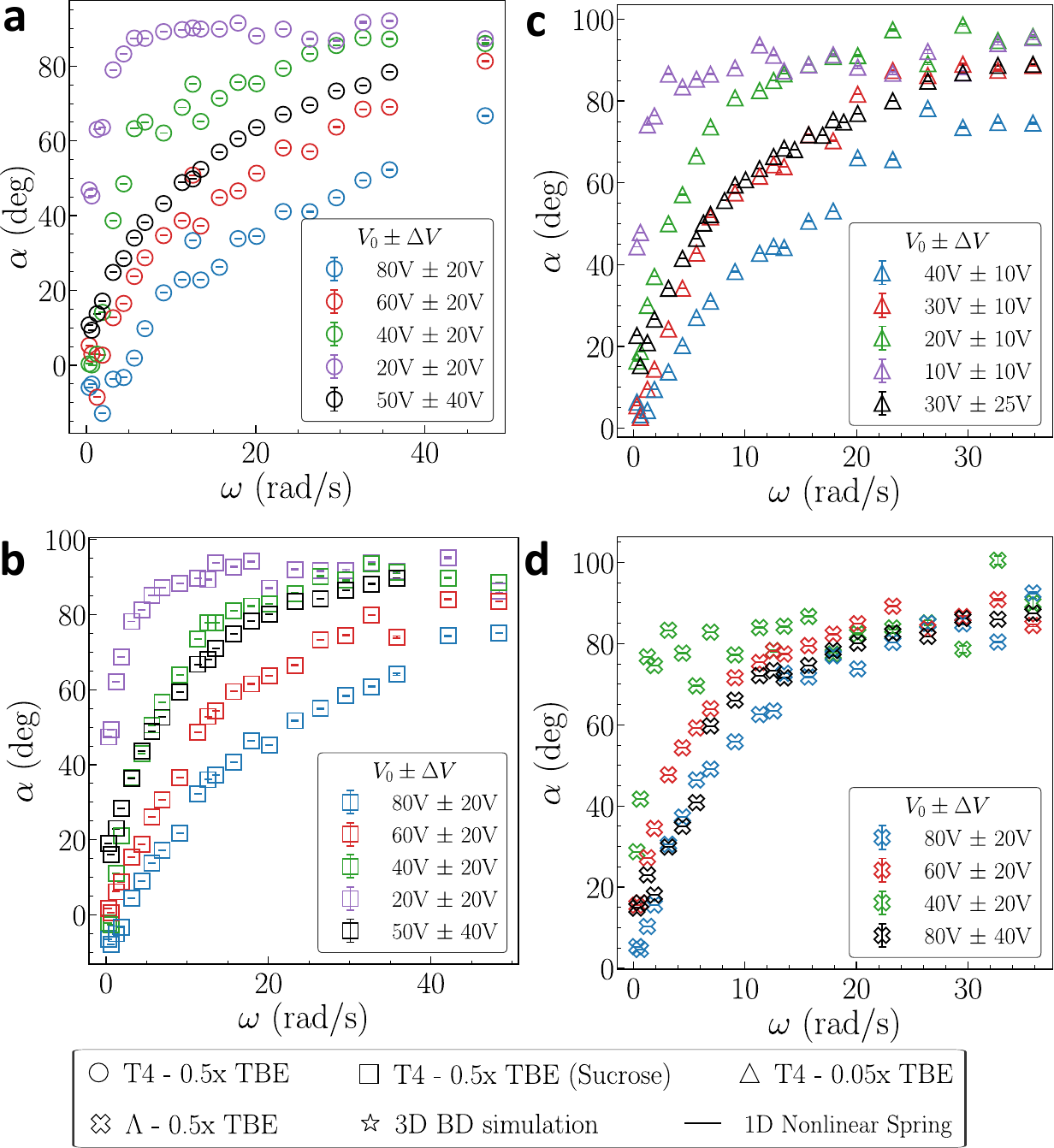}
    \caption{\textbf{a-d.} Phase lag ($\alpha$) versus angular frequency ($\omega$) recorded in experiments.}
    \label{SI_phase}
\end{figure*}

The plots of $\alpha$ versus $\omega$ for all solution conditions discussed in this work are shown in \Cref{SI_phase}.

\clearpage
\twocolumngrid
\section{Phase lag plots}
\subsection{Phase lag from 1D model without the tension correction for strongly stretched condition}
\begin{figure}[!ht]
    \centering
    \includegraphics[width=0.75\linewidth]{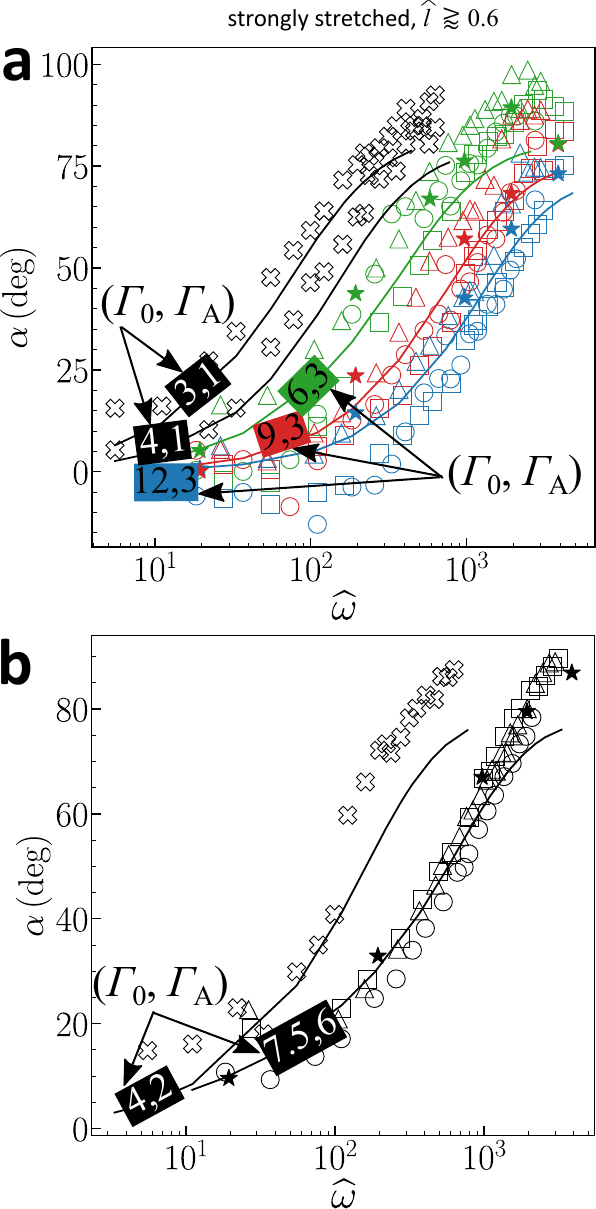}
    \caption{Phase lag ($\alpha$) versus dimensionless angular frequency ($\widehat{\omega}$) - without tension correction for 1D model for strongly stretched condition.}
    \label{SI_alpha}
\end{figure}

Results from both 1D nonlinear spring model (without correcting the phase lag for the tension) and 3D BD model together with experiments is plotted in \Cref{SI_alpha}. The results are for strongly stretched condition ($0.6\lessapprox\widehat{l}$). 

\subsection{Phase lag from experiments for weakly stretched condition}
\begin{figure}[!ht]
    \centering
    \includegraphics[width=0.7\linewidth]{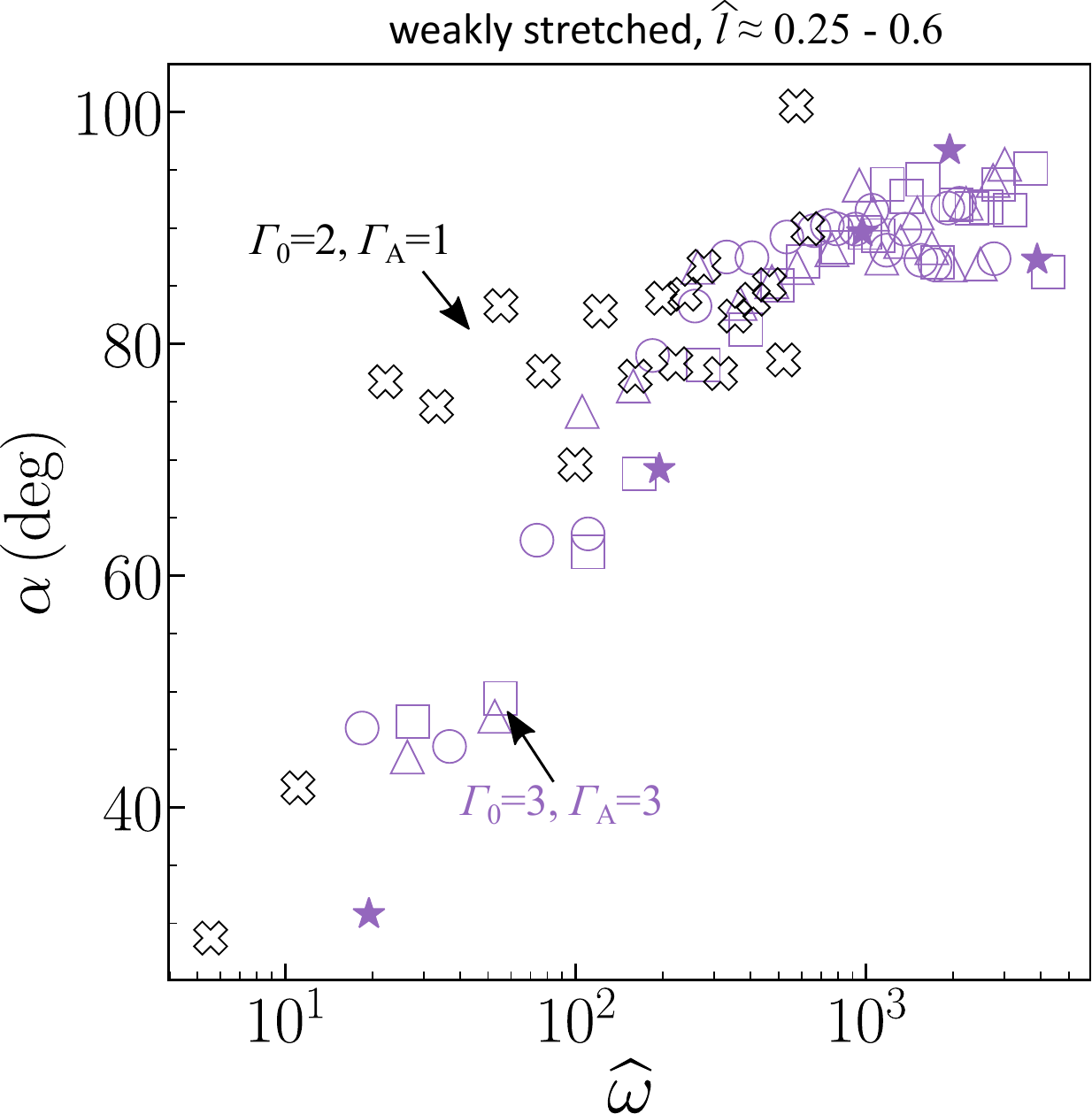}
    \caption{Phase lag ($\alpha$) from experiments for weakly stretched condition.}
    \label{SI_alpha_weak}
\end{figure}

Results from experiments for weakly stretched condition ($\widehat{l}\approx0.25-0.6$) is plotted in \Cref{SI_alpha_weak}. 

\clearpage
\bibliographystyle{apsrev4-2}
\bibliography{refs}